%% file: usenix.tex
\pdfoutput=1
\documentclass[letterpaper,twocolumn,10pt]{article}
\PassOptionsToPackage{hyphens}{url}
\usepackage{usenix,epsfig,endnotes}
\expandafter\def\expandafter\UrlBreaks\expandafter{\UrlBreaks
  \do\a\do\b\do\c\do\d\do\e\do\f\do\g\do\h\do\i\do\j\do\k\do\l\do\m
  \do\n\do\o\do\p\do\q\do\r\do\s\do\t\do\u\do\v\do\w\do\x\do\y\do\z
  \do\A\do\B\do\C\do\D\do\E\do\F\do\G\do\H\do\I\do\J\do\K\do\L\do\M
  \do\N\do\O\do\P\do\Q\do\R\do\S\do\T\do\U\do\V\do\W\do\X\do\Y\do\Z
  \do0\do1\do2\do3\do4\do5\do6\do7\do8\do9}
\usepackage{tcolorbox}
\tcbuselibrary{most}
\usepackage{xcolor}
\usepackage{booktabs}
\usepackage{xspace}
\usepackage{array} 
\usepackage{tabularx}
\usepackage{tikz}
\usetikzlibrary{arrows.meta,calc}
\newcommand{\sysnamebase}{GENIE\xspace}

\newcommand*{\RobustCircled}[2][1pt]{%
    \tikz[baseline=(char.base), scale=0.75]{%
        \node[shape=circle,
              draw=black,
              line width=0.5pt,
              inner sep=#1] (char) {#2};%
    }%
}

\usepackage{tcolorbox}
\usepackage{enumitem}
\definecolor{boxgreen}{HTML}{2E7D32}
\definecolor{boxred}{HTML}{C62828}
\tcbset{lessonbox/.style={enhanced, boxrule=0.5pt, arc=1pt,
  left=3pt, right=3pt, top=2pt, bottom=2pt, toptitle=1pt, bottomtitle=1pt,
  fonttitle=\sffamily\bfseries\small, fontupper=\small,
  before skip=6pt, after skip=6pt}}
\newtcolorbox{learnbox}[1][]{lessonbox, colframe=boxgreen, colback=boxgreen!5, title={Learned#1}}
\newtcolorbox{openbox}[1][]{lessonbox, colframe=boxred, colback=boxred!5, title={Open questions#1}}
\newenvironment{lessons}
  {\par\addvspace{6pt}\tcbset{after skip=4pt}}
  {\par\addvspace{6pt}}
\newlist{boxitems}{itemize}{1}
\setlist[boxitems]{label=\textbullet, leftmargin=0.9em, labelsep=0.35em, itemsep=2pt, topsep=0pt, parsep=0pt}

\AtBeginDocument{%
}

\begin{document}
\date{}

\title{\Large \bf \sysnamebase: Letting Coding Agents Out of the Bottle for Hardware Design}

\author{\normalsize
\begin{tabular}[t]{@{}c@{}}
{\rm Maximilian Jakob Heer, Andrei Girjoaba, Yongjun He, Luhao Liu, Benjamin Ramhorst, Gustavo Alonso, Jonas Dann}\\
\{maximilian.heer, andrei.girjoaba, yongjun.he\}@inf.ethz.ch\\
luhliu@student.ethz.ch\\
\{benjamin.ramhorst, alonso, jonas.dann\}@inf.ethz.ch\\
Systems Group, Dept.\ of Computer Science, ETH Zurich, Switzerland
\end{tabular}
}

\maketitle

\subsection*{Abstract}
FPGAs are used in datacenters, scale-up machines, as SmartNICs and accelerators, and to prototype hardware designs. Yet, in spite of their widespread use, programming them requires deep hardware expertise and remains a difficult task. 
While LLM-based coding agents are increasingly automating the development of system software, hardware presents a far larger design space governed by strict multi-objective constraints requiring throughput, timing closure, resource fit, and host compatibility simultaneously. 
We hypothesize that shells and agents are complementary: the shell confines the design space to a small set of predefined interfaces, and the agent builds the application logic against them.
To test this idea, we present \sysnamebase, an agentic system that raises the level of abstraction from standardized hardware interfaces to plain-English application intent, turning behavioral descriptions into deployable accelerators. Built on the open-source Coyote v2 shell, \sysnamebase pairs interactive specification disambiguation with a sandboxed design loop that uses shell-accurate simulation and data-rich performance feedback to iterate toward designs that are correct, fast, and compatible out of the box with existing software stacks.
We evaluate \sysnamebase{} on four typical datacenter tasks with
open- and closed-weight models, vendor-native and open-source agent
harnesses, and both RTL and HLS as implementation languages. Across 75 design sessions with Claude
models, 91\% delivered an accelerator that works correctly on the FPGA and
72\% came within 10\% of the throughput target, for at most a few tens of dollars per session. \sysnamebase{} thus makes hardware specialization a routine design
decision rather than a multi-year engineering effort.

\input{sections/01_introduction}
\input{sections/02_background}
\input{sections/03_motivation}
\input{sections/04_implementation}
\input{sections/05_evaluation}

\input{sections/06_related_work}

\input{sections/08_conclusion}
\input{sections/09_acknowledgments}

{\footnotesize \bibliographystyle{acm}
\bibliography{sample}}

\end{document}

%% file: sections/01_introduction.tex
\section{Introduction}

With the end of Dennard scaling and the slowdown of Moore's law, computer architecture has entered a \emph{new golden age}~\cite{golden_age_computer_architecture}, in which domain-specific accelerators, developed through hardware-software co-design for key workloads, replace general-purpose CPUs, especially in the cloud.
GPUs~\cite{gpu_datacenter}, TPUs~\cite{tpu_datacenter}, and other AI accelerators dominate machine learning workloads~\cite{he2026hetrl, he2025llmstation}, and SmartNICs and FPGAs have become an established part of infrastructure for the datacenter~\cite{fpga_datacenter_survey, fpga_cloud, fpga_datacenter_future}.
By combining reconfigurability with deeply pipelined stream computation, FPGAs have been deployed for network virtualization~\cite{ms_catapult, azureboost, azure_networking, fpga_fidas_security}, database acceleration~\cite{aws_aqua, x_engine_fpga_database, oasis_fpga_database, faery_fpga_database, non_relational_db_fpga, he2026chameleon+}, real-time ML inference~\cite{ms_brainwave_1, ms_brainwave_2}, and genomics~\cite{aws_genetic_workloads_1, aws_genetic_workloads_2}, and as vehicles for prototyping new architectures~\cite{kunlun_fpga_processor}.
This trend is supported by steadily improving tooling. High-level synthesis lets
developers describe hardware in C/C++ rather than RTL~\cite{programming_fpgas_survey},
and FPGA shells~\cite{fos_shell,
apiary_shell, feniks_shell, optimus_shell, tapasco_shell, harmonia_shell,
miliadis_shell, amorph_os_shell, coyote_v1, coyote_v2} raise the level of abstraction
further by encapsulating PCIe, networking, and off-chip memory behind standardized
interfaces and managing partial reconfiguration. What remains as a hard problem is designing, verifying and optimizing the application kernels.

Meanwhile, agents based on large language models (LLMs) have begun to change how software is built. Agentic development pairs LLMs with harnesses~\cite{swe_agent} that give them tool access to write, compile, and test code. Such agents now generate bespoke, workload-specific software, including databases~\cite{bespoke_olap, gen_db, jetstream}, data analytics
platforms~\cite{ai_software_factory}, and optimized algorithms and GPU
kernels~\cite{alpha_evolve, kernel_bench}. Recent work extends this to hardware, with benchmarks for agentic RTL and HLS generation~\cite{verilog_eval, verilog_eval_revisited, RTLLM, open_RTLLM, HLS-EVAL, res_bench, agentic_frontier}, timing optimization~\cite{latch_timing_closure, pact_timing_closure}, and fully agent-driven, specification-based IP and chip designs~\cite{spec2rtl, design_conductor, horizon}. However, many of these efforts target small, self-contained kernels that are less representative of actual stream processing accelerators~\cite{ahrr, verilog_eval, verilog_eval_revisited}. More critically, recent works~\cite{FPGAgent, hsco_bench} demonstrate that logically correct hardware kernels don't necessarily translate to deployable accelerators, and that the actual difficulty lies in systems integration, i.e., managing data exchange with the host and interacting with application software.  

This problem is rooted in the hardware design process, which couples a vast, multi-objective design space with expensive feedback: a design must be correct, sustain its target throughput, close timing, and fit the device, yet finding out whether it does takes hours of synthesis and place-and-route. Our approach thus relies on two insights. First, \emph{agents are only as good as the abstractions they design against}: FPGA shells, built to save developers from reinventing the infrastructure layer for every new task, are even more valuable to agents, as they reduce system design to kernel design and make design feedback cheaper and more reliable. Second, \emph{the bottleneck for efficient agents is not code generation, but judging, early and reliably, whether kernels are correct, fast and deployable}: shell-accurate simulations and timing estimates can sufficiently approximate full, time-consuming build runs to efficiently steer the agent to performant kernels, and reliability can be enhanced through an iterative design process with preservation of conservative designs as fallback solutions. 

Building on these two insights, we present \sysnamebase{}, which pairs the Coyote~v2 shell~\cite{coyote_v2} with an isolated, contract-driven agentic system that turns plain-English behavioral descriptions into deployable FPGA accelerators. While the individual components -- shells, coding agents, simulators -- already exist, \sysnamebase is the novel system that efficiently composes them into three trust-separated stages: an interactive specification session that resolves ambiguity via concrete input/output examples to lock in a design card and a hidden golden model; a design session, isolated in an unprivileged Linux namespace, that iteratively synthesizes HLS or RTL kernels against deterministic, shell-accurate verification tools via a rate-limited command broker; and a decoupled build gate that runs partial-reconfiguration place-and-route in throughput-and-resource-ranked order. Its built-in extensibility allows us to evaluate any open- or closed-weight LLM with various coding harnesses for hardware design tasks. Through these features, \sysnamebase{} thus raises the level of abstraction once more compared to shells, from hardware interfaces to application intent specified in plain English. 

Today, the \emph{golden age of specialization} pays off mainly for the few key workloads that justify a dedicated hardware team. \sysnamebase{} changes this calculation: across 75 design sessions on four realistic datacenter tasks, it delivered an accelerator that works correctly on the FPGA in 91\% of them (95\% with Opus~5.5) without human intervention after sign-off, and in 72\% the accelerator came within 10\% of the stated throughput target on hardware (\autoref{fig:reproducability}), for a few tens of dollars per design session. Custom hardware thus comes within reach of workloads that never justified the cost of a dedicated hardware design team. 

In summary, the paper makes the following contributions:
\begin{itemize}
  \item \textbf{An isolated, contract-driven architecture for agentic accelerator design.} \sysnamebase{} decouples interactive, data-driven specification disambiguation from kernel design, using Linux namespace sandboxing and a command broker to prevent reward hacking against the hidden golden model and held-out test cases while exposing deterministic, accurate feedback tools.  
  \item \textbf{Trusted, data-rich feedback.} By pairing shell-accurate simulation with a throughput-and-resource-ranked leaderboard and a partial-reconfiguration build gate, \sysnamebase enforces hard functional and resource constraints without waiting for multi-hour place-and-route runs. In our ablation (\autoref{subsec:feature_reduction}), the agent falls back to internal estimations and delivers less than a quarter of the targeted throughput when its access to the \sysnamebase-provided feedback tools is restricted. 
  \item \textbf{Modular design for optimized configurations.} By exposing all verification and profiling tools as plain CLI commands, \sysnamebase decouples tool usage from specific agent harnesses and LLM providers—enabling drop-in operation across proprietary and open-source harnesses as well as closed- and open-weight models. \sysnamebase's externalized tools specifically pay off when frontier models are combined with a minimal bash-only harness: forced to rely more on the provided tools, GPT-6.2~Sol delivers the same performance as in its native harness at an order of magnitude lower cost. 
\end{itemize}

%% file: sections/02_background.tex
\section{Hardware Design Flow and Tooling}
To understand \sysnamebase's design space, we give a short overview of hardware design and the specific details of Coyote v2. 

\subsection{Hardware Design for FPGAs}
FPGAs implement custom circuits on a grid of configurable resources (look-up tables,
registers, block RAM, and DSP slices) connected by a programmable interconnect.
The performance is limited by the data and pipeline parallelism a design extracts from these resources, since the product of datapath width and clock frequency, divided by the initiation interval (II), determines the achievable streaming throughput. The clock frequency is bounded by the \emph{critical path}, the slowest register-to-register path. Deep logic and high fan-out lengthen these paths, but they can be shortened by restructuring logic or adding pipeline stages at the expense of increased resource utilization and more routing congestion. The objectives therefore pull against each other and complicate the hardware design task: widening a datapath raises throughput, but lengthens paths and consumes resources.

These trade-offs become visible only gradually as a design moves through the
toolchain (Table~\ref{tab:ladder}). Designs are written either in RTL
(SystemVerilog/VHDL) or in C/C++ for high-level synthesis (HLS). Functional behavior can be checked early, through C simulation or cycle-accurate RTL simulation. HLS synthesis reports the achieved II, estimated resources and clock period within minutes, but its estimates can be optimistic. Logic synthesis then maps the design to FPGA primitives, and place-and-route assigns these to physical resources and wires them, which can take hours. Each stage is thus slower but more trustworthy than the one before, and the
expensive stages decide whether a design is deployable.

\begin{table}[t]
\centering
\footnotesize
\setlength{\tabcolsep}{3.5pt}
\begin{tabularx}{\columnwidth}{@{}l>{\raggedright\arraybackslash}Xll@{}}
\toprule
\textbf{Stage} & \textbf{Feedback} & \textbf{Time} & \textbf{Fidelity} \\
\midrule
C sim.\ (HLS)  & Functional behavior                 & [s]     & Functional \\
HLS synthesis  & II, est.\ resources and clock       & [min]   & Estimate \\
RTL/co-sim.    & Cycle-accurate behavior, throughput & [min]   & High \\
Logic synth.   & Resources            & [min]   & Moderate \\
Place \& route & Timing, routability                 & [h]     & Exact \\
On hardware    & End-to-end behavior                 & +[s]    & Exact \\
\bottomrule
\end{tabularx}
\caption{The FPGA tooling feedback ladder: each stage is slower but more accurate than the last.}
\label{tab:ladder}
\end{table}

\subsection{Designing for the Coyote v2 Shell}
\begin{figure}[t]
    \centering
    \includegraphics[width=\linewidth]{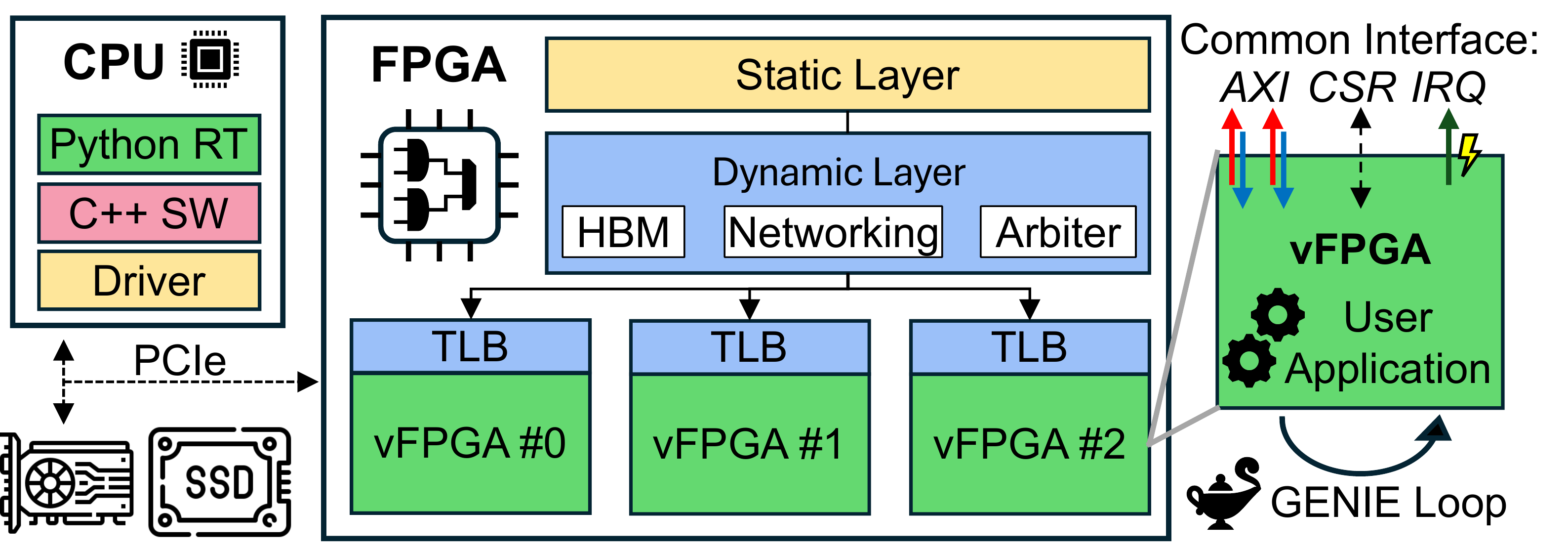}
    \caption{Overview of the Coyote v2 shell with the integration of \sysnamebase{} for designing vFPGA-hosted applications.}
    \label{fig:cyt_overview}
\end{figure}

\sysnamebase{} builds on Coyote~v2~\cite{coyote_v2}, an open-source shell that provides interfaces for PCIe, memory (through MMUs)~\cite{shinano} and networking~\cite{roce_balboa, scenic} in upper shell layers as services for an application layer of partially reconfigurable regions called vFPGAs (Figure~\ref{fig:cyt_overview}). Concurrent usage and independent reconfiguration of multiple vFPGAs turn Coyote~v2 into a multi-tenant accelerator. \sysnamebase is restricted to designing functional hardware kernels for vFPGAs, leaving all infrastructure to the existing and optimized upper layers (\autoref{fig:cyt_overview}). Five properties of this model make it a natural target for \sysnamebase{}.

\textbf{A constrained design space:} Every vFPGA exposes the same interface: a control bus for
user-defined registers; parallel AXI streams to host memory, card memory and the
network; queues for DMA from hardware; and an interrupt channel. Together with the
region's resource budget and clock, this interface sets the constraints for the agent, avoiding a vast and uncontrollable design space.

\textbf{A comprehensive simulation suite:} Coyote~v2 includes a simulation environment for vFPGAs that exposes the same interface as the hardware. The same host code that drives a deployed vFPGA is used to drive the simulation, so that a design can be tested end-to-end, including its software integration, before a bitstream exists. For \sysnamebase, this improves the value of simulations, as it turns these quick feedback loops into system-level checks rather than kernel-only checks. 

\textbf{Faster iterations:} Applications are built against a pre-built shell, so
place-and-route and timing closure cover only the agent's own logic, and the
resulting partial bitstream deploys in tens of milliseconds instead of about a minute
for full reprogramming. This shortens the last, most time-consuming steps of the feedback ladder (Table~\ref{tab:ladder}).

\textbf{Applications untrusted by design:} Coyote~v2 treats vFPGA logic like an untrusted OS process: each vFPGA has its own MMU for strictly separated memory accesses, per-stream crediting confines streaming backpressure to the vFPGA that causes it, and a failed reconfiguration is discarded while the previous kernel is kept online. \sysnamebase{} relies on this design principle to deploy agent-generated hardware without risking the host or other tenants.

\textbf{Direct deployability:} Coyote~v2's Linux driver, C++ API and Python runtime expose vFPGAs to host software much like processes and threads, so a finished design is immediately usable from existing software stacks. The platform also provides support for direct memory access to GPUs~\cite{ropeerto} and NVMe SSDs~\cite{scenic}, integrating \sysnamebase{}-generated designs directly into heterogeneous computer systems.

%% file: sections/03_motivation.tex
\section{Motivation and Design Requirements}
\label{sec:design_requirements}
\begin{figure*}[t]
    \centering
    \includegraphics[width=\linewidth]{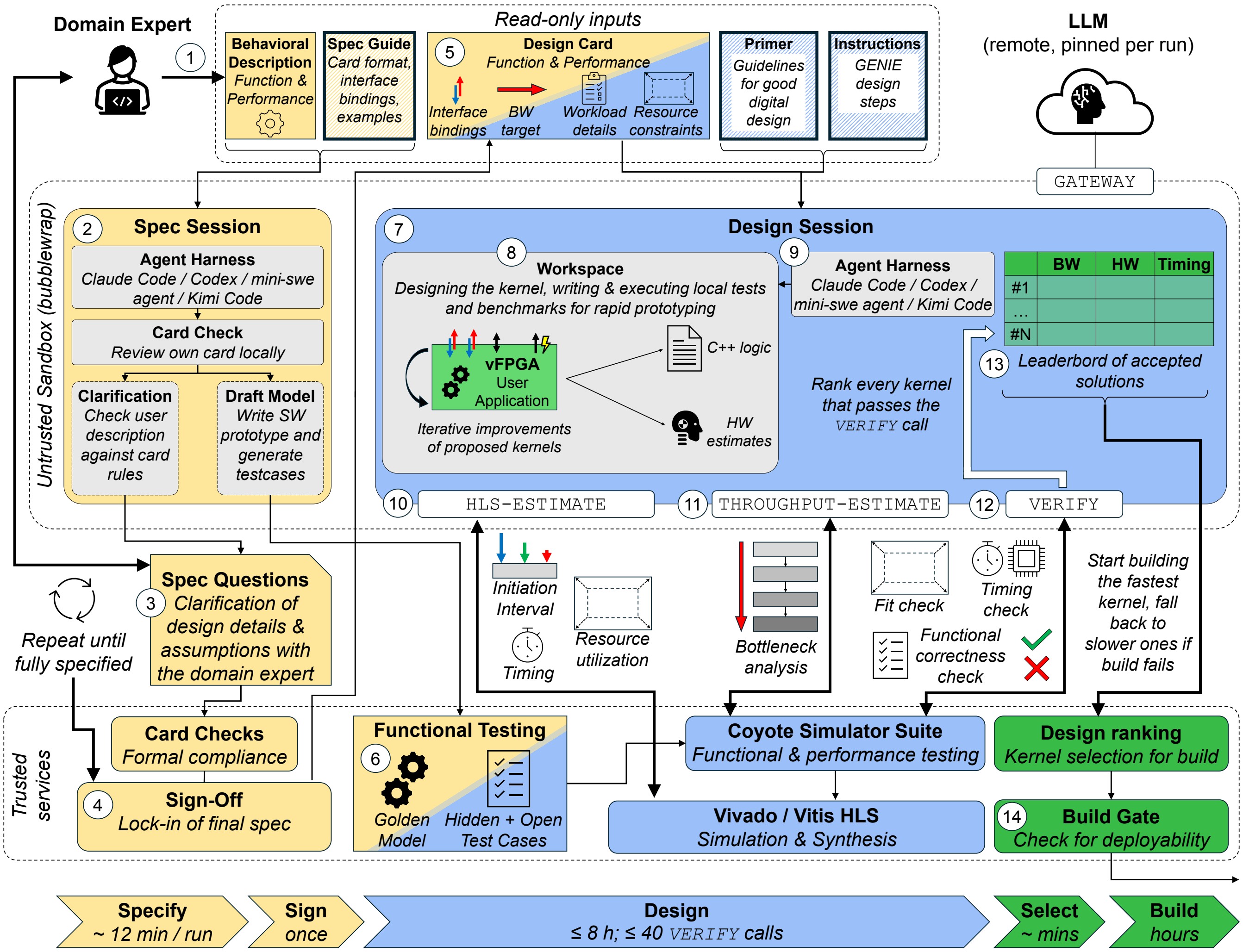}
    \caption{Schematic overview of \sysnamebase, separated into spec session, design session and final build gate. Agents work in an untrusted sandbox (middle band), see read-only inputs (top band) and reach the trusted, independent services (bottom band) only through the calls in the sandbox wall.}
    \label{fig:genie}
\end{figure*}

Informed by the existing work on agentic loops for software generation and our experience with complex FPGA projects, we identify four key requirements for the design of \sysnamebase{}: 

\textbf{R1 -- Ranked priority of design targets:} In agentic software development, a
functionally correct program is already deployable, so performance optimization can
start as soon as correctness is achieved~\cite{kernel_bench, pie_code_optimization}.
In hardware, however, a working bitstream requires not only functional correctness, but also
that the design fits the available resources, can be routed, and, most notably,
closes timing at the target clock~\cite{FPGAgent}. Only then can throughput be
optimized. As a deployment-focused system, \sysnamebase{} therefore ranks its
targets strictly: functional correctness first, then timing closure and resource fit
as hard constraints, and throughput last, pursued best-effort against a user-set performance goal.

\textbf{R2 -- Sandboxed agents working with external feedback:} Agentic harnesses and design loops are vulnerable to reward hacking by the underlying LLMs: when given access to their own evaluation data, agents tend to exploit it by modifying tests and scoring code~\cite{metr_reward_hacking, impossiblebench}, overfitting to visible tests~\cite{horizon} and overstating achieved performance~\cite{kernelbench_verified}. At the same time, agentic use of hardware tooling is not without risk, as stalling logic simulations or memory exhaustion during synthesis can block the entire build server. \sysnamebase{} must therefore employ sandboxing for its agents to prevent tampering with performance evaluation and to ensure containment of potential tool failures. This includes providing reliable external feedback to the agent.  

\textbf{R3 -- Usability for domain experts:} Most existing FPGA-tooling lowers the effort of hardware design, but not the required expertise~\cite{are_we_there_yet, harmonia_shell, LAAFD}. Exceptions are projects such as hls4ml~\cite{hls4ml} and FINN~\cite{finn_1, finn_2} that demonstrate accessibility of FPGAs for domain experts when the tool interface is oriented toward the domain purpose (e.g., pretrained ML-models for inference acceleration). \sysnamebase{} must extend this principle
beyond a single class of models: it must extract algorithmic intent from open-ended
behavioral descriptions in plain English, while requiring no hardware knowledge from
the user.

\textbf{R4 -- Building with extensibility in mind:} Agentic systems for hardware
generation operate in a fast-moving field. On the one hand, the length of tasks that
frontier models can complete autonomously has doubled roughly every seven months
since 2019~\cite{metr_time_horizons}, and the leading LLM changes every few months.
On the other hand, the hardware and software landscape keeps diversifying, with new
FPGA generations, design tools, and systems software. To stay
future-proof, \sysnamebase{} must decouple its core logic from the components it
builds on, so that models, harnesses, design languages, and target boards become
replaceable and extensible parts of the system.

%% file: sections/04_implementation.tex
\section{\sysnamebase System Architecture}
\label{sec:system_architecture}

To transform user-defined behavioral descriptions into deployable datastream accelerators, \sysnamebase is composed of three consecutive stages, shown from left to right and color-coded in \autoref{fig:genie}: the spec session \RobustCircled[0.5pt]{\scriptsize 2} (yellow) uses an iterative approach based on specific questions to turn user intent into a design card as a fixed design contract \RobustCircled[0.5pt]{\scriptsize 5}. Following the design requirement for agent sandboxing and de-risking (\textbf{R2}), this is then used as a clean-slate starting point for the subsequent design session \RobustCircled[0.5pt]{\scriptsize 7} (blue), in which the agent develops and iteratively improves the vFPGA kernel. The design of this stage is directly informed by \textbf{R2} again, as only independent external tool calls to deterministic, non-agentic verification and performance testing tools (\RobustCircled[0.5pt]{\scriptsize 10} -- \RobustCircled[0.5pt]{\scriptsize 12}) can accept such a kernel. It also incorporates the requirement for ranked priority of design targets (\textbf{R1}), as kernel designs are accepted based on functional correctness and fulfilled resource and timing constraints first, but internally ranked by performance \RobustCircled[0.5pt]{\scriptsize 13}. Based on this ranking, the final build gate \RobustCircled[0.5pt]{\scriptsize 14} (green) selects accepted kernel designs for attempted builds. 

The rest of this section follows one design through the entire system, from description to design card (\autoref{subsec:spec_session}), the design session and its tools (\autoref{subsec:design_session}), selection and the build gate (\autoref{subsec:build_deployment}), the isolation mechanism used for all three (\autoref{subsec:isolation_containment}) and the module boundaries that keep the system replaceable part by part (\autoref{subsec:extensibility}).\footnote{\sysnamebase's code was written with the assistance of coding agents (Claude Opus 5.5); all results were validated by deployment on FPGAs.}

\subsection{User-Facing Interface and Spec Session}
\label{subsec:spec_session}

The spec session \RobustCircled[0.5pt]{\scriptsize 2} turns a plain-English task description into an executable specification, which consists of a \emph{golden model} \RobustCircled[0.5pt]{\scriptsize 6} (a Python reference implementation and its test cases) and a \emph{design card} \RobustCircled[0.5pt]{\scriptsize 5} that fixes the interface and the performance and resource targets. Both bind all later stages, since every design is simulated against the golden model and must meet the targets of the card.

The design of the spec session is informed by recent findings on agentic development: coding agents tend to fill gaps in underspecified tasks with their own assumptions and seldom ask for clarification~\cite{ambig_swe, human_eval_comm, clarify_gpt}, and users without AI expertise do not reliably write complete prompts~\cite{johnny}. \sysnamebase addresses both problems to stay accessible to domain experts (\textbf{R3}) by forcing the spec agent to ask for clarification and to translate the user's intent into an executable specification.

The user describes the task \RobustCircled[0.5pt]{\scriptsize 1} in terms of their domain by naming the computation, the format of inputs and outputs, and the target throughput. The spec agent derives all hardware details from the spec guide, which describes the card format, the interface bindings and examples. Where correctness on specific data matters, the user can attach input vectors with expected outputs, for instance from an existing software implementation. These become test cases that every design must pass.

From this input, the spec agent writes the golden model, a seeded generator for test inputs, and the design card. The card binds the kernel to the streaming interface of its vFPGA and sets workload limits, a throughput target and a resource budget. Trusted card checks run the golden model on every case, confirm that it reproduces the attached vectors, and thus ensure correctness of the internal model of the requested kernel. Each draft comes with a review \RobustCircled[0.5pt]{\scriptsize 3}. The spec agent asks \textit{questions} where the description admits more than one reading, states \textit{assumptions} where the description omits details, and proposes \textit{implementation defaults}. Each question shows an input on which the readings produce different outputs, so the user decides on data rather than on code~\cite{ti_coder_tse}. The user has the option to reject the draft, send it back with answers, or sign it off \RobustCircled[0.5pt]{\scriptsize 4}. On send-back, the answers are appended to the description, and the next round regenerates the golden model and card from the extended text. The description stays the single source of the specification and becomes more complete with every round. \emph{Sign-off} starts the design session from the signed state alone.

The spec session also serves \textbf{R1}, \textbf{R2} and \textbf{R4}. Functional correctness, the first target of \textbf{R1}, is decided by an executable reference instead of LLM judgment, because a design is accepted only if its outputs match the golden model the domain expert signed. The design agent only reads the card but can neither see nor modify the golden model or the held-out cases, which rules out passing by editing the tests or copying the reference (\textbf{R2}). Because the signed specification is independent of the model and its harness, later runs can reuse it. Thus, various models and harnesses can be compared against the same reference (\textbf{R4}).

\subsection{Design Session and Tool Use}
\label{subsec:design_session}

The design session \RobustCircled[0.5pt]{\scriptsize 7} turns the signed specification into a vFPGA kernel. The design agent is free in how it writes and tests its code, but \sysnamebase provides external, deterministic and trusted measurements (\autoref{tab:tools}) that decide whether a kernel is accepted. The development process toward acceptance relies on a staged set of checks whose cost grows with their fidelity, from local tests that take seconds to a full evaluation by the system, ordered by the targets of \textbf{R1}.

The agent harness \RobustCircled[0.5pt]{\scriptsize 9} runs in a sandbox and is guided by read-only inputs: the design card \RobustCircled[0.5pt]{\scriptsize 5}, instructions that state the targets of \textbf{R1} as constraints and system prompt, a performance primer with best practices for efficient digital design, and code templates for the vFPGA interface. Since the user brings no hardware knowledge (\textbf{R3}), \sysnamebase embeds it in these meta-files for the design agent. In its workspace \RobustCircled[0.5pt]{\scriptsize 8}, the agent writes the kernel in HLS C++ or RTL, compiles it, and runs its own tests and synthesis estimates without leaving the sandbox. These tests are cheap to run for the agent and guide its development steps, but never count toward acceptance.

\begin{table}[t]
\centering\footnotesize
\setlength{\tabcolsep}{4pt}
\begin{tabularx}{\linewidth}{@{}>{\raggedright\arraybackslash}p{0.25\linewidth}>{\raggedright\arraybackslash}X>{\raggedright\arraybackslash}X r@{}}
\toprule
Call & Description & Returns to the agent & Budget \\
\midrule
\texttt{HLS-ESTIMATE} \RobustCircled[0.5pt]{\scriptsize 10} & HLS synthesis of the kernel & Clock estimate, initiation intervals, resources & 20 \\
\texttt{THROUGHPUT-\allowbreak ESTIMATE} \RobustCircled[0.5pt]{\scriptsize 11} & Simulation of the throughput only & Rate against the target, bottleneck stage & 10 \\
\texttt{VERIFY} \RobustCircled[0.5pt]{\scriptsize 12} & Synthesis with clock gate, fit check, simulation of all cases against the golden model, throughput measurement & Verdict per gate and per case, calls left; rate, cycles and bottleneck stage (configurable) & 40 \\
\bottomrule
\end{tabularx}
\caption{Calls available to the design agent, with their default budget per run. Only \texttt{VERIFY} can accept a design.}
\label{tab:tools}
\end{table}

Beyond its workspace, the agent has three calls \RobustCircled[0.5pt]{\scriptsize 10}--\RobustCircled[0.5pt]{\scriptsize 12} (Table~\ref{tab:tools}) to \sysnamebase-provided external services. These allow the agent to get an unbiased, external judgment of its current kernel design in terms of functional correctness, timing and resource constraints as well as throughput performance. By testing on input vectors invisible to the agent, this structure prevents overfitting to limited test data and exploitation of the benchmark (\textbf{R2}). Each call has a budget per run to control the development time and cost for a task. The calls are plain commands, so any agent harness that can execute shell commands can use them with any model the gateway admits, following the requirement for extensibility and modularity (\textbf{R4}).

\texttt{VERIFY} \RobustCircled[0.5pt]{\scriptsize 12} is the only call that can accept a kernel. It applies the targets of \textbf{R1} as hard pass/fail gates: the Coyote~v2 simulator suite must reproduce the golden model's outputs on every development and held-out case for functional correctness. An out-of-context synthesis run is used to estimate whether the design meets the clock limit and fits the vFPGA's resource budget. Throughput is then measured with specific test cases noted on the design card, as a best-effort goal rather than a gate. To make the most of this relatively slow call, the agent receives a data-rich response to it: besides a verdict for each gate and each case, it also receives the simulated throughput, the cycles per case and a performance report that names the pipeline stage limiting throughput. This report is the third source of hardware knowledge after templates and primer (\textbf{R3}). 

Every design accepted by passing the hard gates of \texttt{VERIFY} enters the leaderboard \RobustCircled[0.5pt]{\scriptsize 13}, which ranks designs in the order of \textbf{R1}, first by achieved throughput and then by resource footprint. The session ends when the agent stops or a budget runs out; by default, it has 8~hours of wall time and 40 \texttt{VERIFY} calls.

\subsection{Selection, Build Gate and Deployment}
\label{subsec:build_deployment}

Timing closure is a hard constraint of \textbf{R1}, but it is decided only by a full place-and-route run instead of the out-of-context synthesis used during \texttt{VERIFY} to avoid hours of waiting time for the agent, a direct consequence of the time cost associated with FPGA tooling (\autoref{tab:ladder}). Estimates such as the HLS clock estimate do not reliably predict timing failures, so \texttt{VERIFY} can only approach timing closure conservatively, by applying a clock limit tighter than the target period to the estimates. \sysnamebase therefore treats buildability as a separate stage, checked across all accepted kernel designs.

When the session ends, the build gate \RobustCircled[0.5pt]{\scriptsize 14} selects the highest-ranked kernel from the leaderboard \RobustCircled[0.5pt]{\scriptsize 13} and builds it into the vFPGA against the pre-built and locked shell at target clock speed with Vivado's partial-reconfiguration flow. If the build misses timing, the gate moves on to the next design in ranking order. A session thus yields its best buildable design from the leaderboard, which is not necessarily its fastest. 

The built design is loaded by partial reconfiguration into a running Coyote~v2 shell on an AMD Alveo U55C, next to other tenants~\cite{coyote_v2}. In this step, Coyote~v2 as an abstraction layer helps with two central design requirements of \sysnamebase. First, simulation and hardware share one software backend. The on-card test therefore repeats the card's cases with the same host software that drove the kernel in \texttt{VERIFY}, and the user obtains a hardware-checked accelerator without operating any tools (\textbf{R3}). Second, Coyote v2 abstracts the targeted FPGA. The agent designs against the vFPGA interface and never sees the FPGA itself, so moving \sysnamebase to another board supported by Coyote~v2 requires only a new shell profile, not a change to the loop (\textbf{R4}).

\subsection{Isolation and Containment Techniques}
\label{subsec:isolation_containment}

As specified in \textbf{R2}, agentic design loops are subject to both agents tampering with their evaluation and dangerous code or tool calls that stall or exhaust the shared build host. \sysnamebase addresses these problems by treating agentic output as untrusted and relying on two design principles:  

\paragraph{Division of components in separated trust zones.} Every component of \sysnamebase belongs to one of three trust zones, visualized as bands in~\autoref{fig:genie}. \emph{Read-only inputs} contain the unchangeable knowledge of the agent, consisting of the task-specific design card and the general system prompt, the performance primer on digital design and coding templates. They supply the hardware knowledge that a domain expert, unlike an FPGA designer, lacks (\textbf{R3}) and are treated as ground truth for all operations. The \emph{untrusted sandbox} is the agentic playground for iterative development of the spec and kernel by the agent. Finally, the \emph{trusted services} are the second root of trust in \sysnamebase, as these are external, deterministic and non-agentic evaluation mechanisms that impartially check the produced designs against hidden test cases. To separate the zones, all tool calls go through a broker that enforces the run budgets and prevents never-ending sessions. 

\paragraph{Enforcement with bubblewrap.} Directly informed by industry best practice for agent containment~\cite{microsoft_bubblewrap}, every session runs in a bubblewrap sandbox~\cite{bubblewrap} built from unprivileged Linux namespaces, without root privileges. Its mount namespace contains only the workspace (read-write) and the inputs and toolchain (read-only). The golden model, held-out cases, verdicts and harness source are not hidden files; they do not exist in the sandbox's file view. The network is restricted to loopback, with the gateway as its only endpoint.

\subsection{Extensibility and Implementation}
\label{subsec:extensibility}

To meet \textbf{R4}, \sysnamebase places models, harnesses, design languages and platforms behind the abstractions it already uses for isolation (\autoref{subsec:isolation_containment}). Each of them can be replaced on its own.

\emph{Models} are reached through the gateway, which holds the API key, pins the model and logs usage. Requests to the Anthropic API pass through unchanged. For third-party serving providers like OpenRouter, the gateway uses LiteLLM~\cite{litellm} to translate the harness's requests into the providers' OpenAI-compatible API. \emph{Harnesses} see the workspace, the read-only inputs and the tools of Table~\ref{tab:tools} as shell commands. These commands form the agent-computer interface~\cite{swe_agent}, so any harness that runs shell commands can drive the loop. We use Claude Code~\cite{claude_code} for Anthropic models, Codex~\cite{codex} for LLMs by OpenAI, Kimi Code for open-weight LLMs by Moonshot AI~\cite{kimi_code}, and, as an open-source alternative, mini-swe-agent~\cite{mini_swe_agent, swe_agent}, which acts only through bash. All design sessions can deal with both Vitis HLS and SystemVerilog as \textit{design languages}, which share the same \texttt{VERIFY} call and differ only in their templates and estimate tools.

%% file: sections/05_evaluation.tex
\section{Evaluation}
\label{sec:evaluation}
As recent research indicates~\cite{ai_agent_evaluation_methodology, ai_agent_evaluation_methodology_2}, the complexity of combining difficult tasks, powerful models and harnesses creates potential pitfalls for evaluation, leading to erroneous or simplified insights. We therefore evaluate \sysnamebase on typical data-processing tasks from our area of expertise with repeated runs, changing one thing at a time from a default setup. Our ablation studies answer four core questions: 

\begin{enumerate}
    \item How well does \sysnamebase perform with cheaper LLMs compared to top-of-the-line models (\autoref{subsec:llm_ablation}) across the different tasks? 
    \item How consistent is \sysnamebase in producing designs for the same task description in repeated runs (\autoref{subsec:reproducability})? 
    \item Which parts of \sysnamebase's feedback loop have the biggest impact on the produced design and could thus carry over to future agentic systems (\autoref{subsec:feature_reduction})?
    \item How well does \sysnamebase handle various harnesses and multi-vendor LLMs (\autoref{subsec:open_weight_models}, \autoref{subsec:harness_model_dependency})? 
\end{enumerate}

\begin{figure*}[t]
    \centering
    \includegraphics[width=\linewidth]{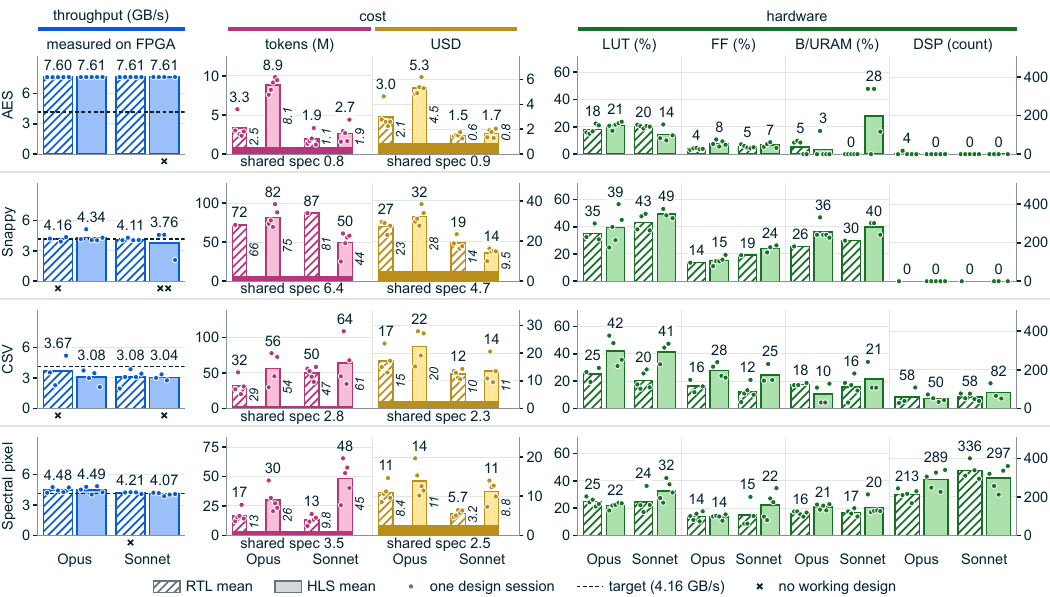}
    \caption{Design session results for Claude Sonnet 5.5 and Claude Opus 5.5 (Claude Code as harness) for all four specified tasks with \sysnamebase. Hardware usage is reported relative to the resources available in the targeted vFPGA (110.5k LUT, 221k FF, 192 BRAM36, 64 URAM, 768 DSP); correct functionality and throughput are measured through on-FPGA deployments. All design sessions for one task are run from the same design card for better comparability.}
    \label{fig:big_graphic}
\end{figure*}

To showcase the capabilities of \sysnamebase, we decided on four exemplary streaming applications that vary in design complexity: 

\textbf{AES-CTR encryption:} Encryption is one of the most common infrastructure tasks in cloud computing, adding to the \emph{datacenter tax}: Software encryption of RPCs once took about 0.7\% of Google's processing power, which led to offloading the task to dedicated NICs~\cite{PSP_smartnic}. Counter (CTR) mode, the encryption core of AES-GCM~\cite{nist_2}, is the preferred mode for high-speed implementations, because every 16-byte block is encrypted independently. \sysnamebase is tasked with implementing AES-128-CTR as standardized by NIST~\cite{nist_1}, byte-identical to OpenSSL's implementation. Before sending data, the host sets a 16-byte key and a 16-byte starting counter, in the format the description's example vectors show. It then sends a message of 1 B to 1 MiB and gets back a ciphertext of the same length, so the kernel must handle a final partial block without padding. Each message is encrypted on its own, starting again from the starting counter, so no state carries over between messages.

\textbf{Snappy decompression:} Snappy~\cite{google_Snappy} is an LZ77-style compression format from Google, favoring processing speed over compression ratio. A compressed block consists of a sequence of literals, which carry bytes inline, and copies, which repeat up to 64 bytes of the output already written. Compression in general makes up a large fraction of the \emph{datacenter tax}~\cite{datacenter_tax} (i.e., clock cycles used for infrastructure tasks), and Snappy specifically plays a key role for data analytics as the default compression algorithm for Parquet files in Spark~\cite{apache_spark_parquet_docs}. Together with low-level ZStd it handles over 95\% of the bytes compressed in Google's fleet, where (de)compression takes 2.9\% of all CPU cycles~\cite{cdpu_hw_compression}. This operating cost has justified efforts for dedicated Snappy decompressors on FPGAs~\cite{Snappy_tu_delft} and ASICs~\cite{cdpu_hw_compression}. \sysnamebase is tasked with building a decompressor for Snappy's raw block format, without the framing format's chunks and checksums, at 250 MHz in one vFPGA of the three-tenant Coyote~v2 configuration. Before each stream, which carries one compressed buffer, the host writes an output address into the kernel's registers; the kernel writes the decompressed data there by DMA and signals completion with an interrupt, so the task exercises the shell's host interfaces rather than a kernel alone. Performance is evaluated on English text compressed by Google's software compressor. 

\textbf{File decoding:}
File decoding, especially parsing of raw text formats such as CSV parsing, is prohibitively expensive in data processing workloads taking up to 50\% of the runtime~\cite{conf/damon/DannA26}. 
Recent work~\cite{conf/damon/DannW0FF22, oasis_fpga_database} has shown that stream processing can effectively hide the cost of file decoding in the data path.
For this example, the host streams a complete CSV-encoded table, formatted as DuckDB~\cite{conf/sigmod/RaasveldtM19} writes it, to the kernel over a 512-bit AXI4-Stream.
Beforehand, the host sets two control registers: the number of columns (one to sixteen) and a 2-bit type code per column that marks it as integer, floating-point, or string.
The kernel parses the input under full CSV quoting rules, in which quoted fields may contain separators, line breaks and escaped quotation marks.
It discards the header row.
It transposes the table into columnar form: each column is written contiguously to a dedicated host buffer.
Integers are converted to 64-bit values.
Floats are converted to the nearest IEEE 754 binary64 value.
Strings are unescaped and packed in sequence, each terminated by a zero byte.
All columns share a single write stream to host memory.
Each column's values are coalesced and emitted in 4 KiB blocks.
At the end of the input, the kernel reports the number of parsed rows in a status register.

\textbf{Spectral pixel labeling:}  Earth observation archives are moving the analysis close to the data because of their volume. NASA's EOSDIS held 178.7\,PB in 2025 and grew by 160\,TB a day~\cite{eosdis_metrics}. Platforms such as Google Earth Engine label imagery on demand, computing only the map tiles in the user's view~\cite{gorelick_earth_engine, ee_deferred_execution}. Planetary science has the same workload: a mineral map of Mars labels every pixel of an orbital spectrometer's mosaic, 15 billion pixels for CRISM~\cite{seelos_crism}. We take the task from such a pipeline~\cite{agu_mars_abstract}, whose code we obtained from its authors and which was not public when the LLMs were trained. We deliberately wrote the description as a spectroscopist would. We task \sysnamebase with labeling each pixel of the CRISM VNIR mosaic~\cite{seelos_crism}, a spectrum of 83 float32 bands, with one byte. The kernel marks pixels without data and spectra outside a valid range. It labels every other pixel with the mineral group of its nearest centroid, after L2 normalization, mean subtraction and projection onto 8 PCA components. With every batch of 1 to 16,384 pixels, the host sends the model on a second stream (PCA mean and basis, up to 4,096 centroids, and the mineral group for each centroid), so each batch is labeled with its own model and no state is kept between batches. Labels must be byte-identical to the float32 software, but the tests leave out pixels whose squared distances to their two nearest centroids differ by less than $10^{-6}$. Performance is evaluated with up to 64 centroids. 

All applications target the same locked Coyote~v2 shell with three equal-sized vFPGAs (one per SLR, providing 110.5k LUT, 221k FF, 192 BRAM36, 64 URAM, 768 DSP each) on an AMD Alveo U55C. The card's 100 Gb/s line rate is shared by three tenants, so we target a throughput of 33.3 Gb/s ($\approx$ 4.16 GB/s) for all of our kernels.

\subsection{Comparing LLMs and Design Languages}
\label{subsec:llm_ablation}

\begin{figure}[t]
    \centering
    \includegraphics[width=\linewidth]{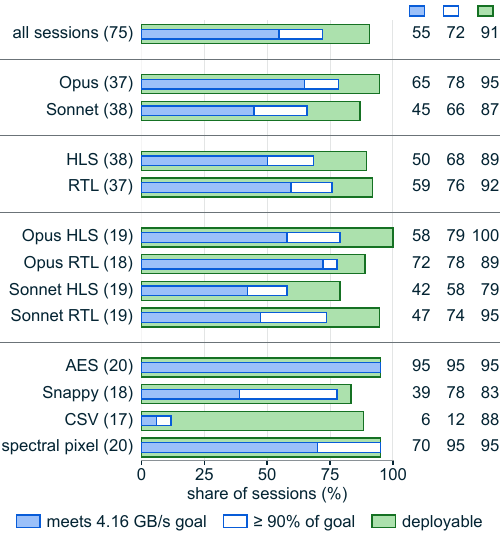}
    \caption{Success rate for deployability and target throughput across models, languages and tasks.}
    \label{fig:reproducability}
\end{figure}

For each task, we ran the spec session once with Claude Opus 5.5 and signed the resulting card after necessary clarifications. All design sessions of a task start from this card, so they differ only in model, design language and variation and allow for conclusions about these impact factors. From each card, we ran Claude Opus 5.5 as an exemplary top-of-the-line model and Claude Sonnet 5.5 as a cheaper variant, each in Vitis HLS and SystemVerilog, with Claude Code as harness and the default budget for time and tool calls. Every resulting bitstream was tested with previously hidden cases in live deployment on the FPGA, giving us 75 data points across all configurations (\autoref{fig:big_graphic}). 

\autoref{fig:reproducability} summarizes the observed deployability and throughput in these experiments: 91\% of them produced a design that meets the hard constraints of \textbf{R1}, closing timing at 250 MHz and working correctly on the FPGA. This share is at least 79\% in every group, and five of the seven recorded failures were Sonnet sessions. Interestingly, these functional on-FPGA failures across Snappy and AES share the same root cause, erroneous state-keeping in the processing pipeline, indicating further potential to increase simulation coverage for such edge cases. Whether a design also meets the 4.16 GB/s target, pursued as best-effort according to \textbf{R1}, depends mostly on the task and thus its implementation complexity for agents. All working AES designs overshoot their goal by nearly $2\times$ ($\approx$ 7.6 GB/s) regardless of model, language or size, and 95\% of the spectral labeling sessions get within 10\% of the performance target. For Snappy, this number falls to 78\%, while agents were almost incapable of approaching the requested performance target for CSV parsing. 
Comparing working designs only, Opus's designs are on average 5\% faster than Sonnet's, and Sonnet's use about as many LUTs but more FFs (10\%), B/URAM blocks (22\%) and DSPs (32\%). Opus, however, costs 1.9$\times$ as much per design session. The difference comes from Sonnet's lower price per token, not from fewer tokens:
averaged over the applications, both used about 35\,M tokens per session. On AES, Sonnet matches Opus's throughput at 22\% of its cost. Since the model is a replaceable part (\textbf{R4}), it can be chosen per task based on assumed complexity.

Comparing RTL and HLS as agentic design tools, we find that neither tool clearly dominates in the core metrics of deployability and performance. RTL sessions, however, were cheaper in seven of eight model-task pairs, needed fewer \texttt{VERIFY} calls and produced generally smaller designs.

\begin{lessons}
\begin{learnbox}
    \sysnamebase allows both cheaper and more expensive models to deliver deployable accelerators reliably; the model only sets the absolute performance ceiling (\textbf{R1, R4}). The difficulty moves from infrastructure and interfaces to the actual algorithm. 
\end{learnbox}
\begin{openbox}
    Is there a reliable way to estimate the complexity of a problem for agentic development during the spec session to guide the choice of LLMs for the design session? Can specialized small language models take over the design session if properly supported by the design loop and extensive pre-planning? 
\end{openbox}
\end{lessons}

\subsection{Consistency of Design Outcomes}
\label{subsec:reproducability}

\begin{table}[t]
  \centering
  \small
  \setlength{\tabcolsep}{3pt}
  \begin{tabular*}{\columnwidth}{@{\extracolsep{\fill}}l ccccc@{}}
    \toprule
    Session                         & 1           & 2            & 3           & 4            & 5            \\
    \midrule
    Dataflow processes              & 7           & 7            & 9           & 4            & 9            \\
    Parse width (B/cycle)           & 16          & 16           & 16          & 64           & 16           \\
    Headers per cycle               & 8           & 8            & 8           & 4            & 8            \\
    History copies                  & 4           & 7  & 4           & 4            & 4            \\
    Banks $\times$ width (bit)      & 32$\times$8 & 4$\times$128 & 32$\times$8 & 4$\times$128 & 2$\times$512 \\
    Copy width (B/cycle)            & 32          & 16           & 32          & 64           & 64           \\
    Read-after-write stall          & no          & yes          & no          & yes          & yes          \\
    \bottomrule
  \end{tabular*}
  \caption{Properties of the microarchitectures of the five Opus~5.5 Snappy sessions (HLS) from the
    same signed card.}
  \label{tab:reproducability_microarchitecture}
\end{table}

\begin{figure}[t]
    \centering
    \includegraphics[width=\linewidth]{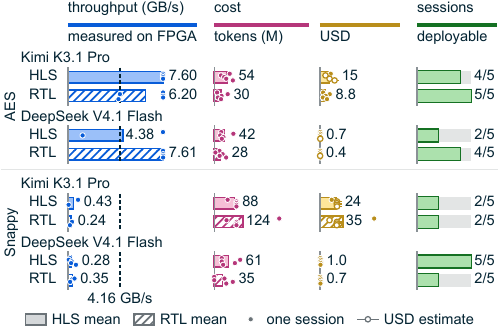}
    \caption{Using DeepSeek V4.1 Flash and Kimi K3.1 Pro with the AES and Snappy design card from \autoref{subsec:llm_ablation}, five runs per configuration.}
    \label{fig:openweight}
\end{figure}

\begin{figure*}[t]
    \centering
    \includegraphics[width=\linewidth]{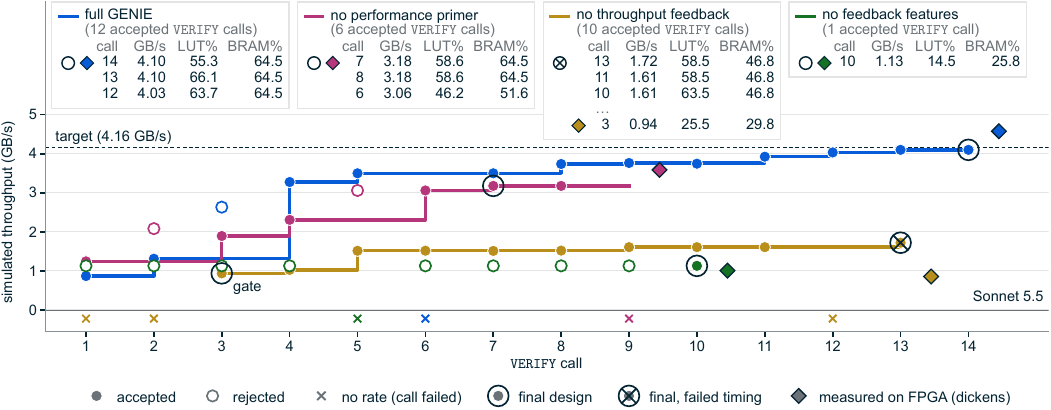}
    \caption{Sonnet 5.5 designing a Snappy kernel for 4.16 GB/s target throughput under various conditions: With full \sysnamebase-features, without access to the performance primer, without access to throughput measurements and without any feedback from the \texttt{VERIFY} calls. The leaderboard tables above indicate all accepted calls and highlight the finally deployed kernel.}
    \label{fig:feature_reduction}
\end{figure*}

To be useful as a design tool for production accelerators for users without hardware expertise (\textbf{R3}), \sysnamebase needs to reliably meet its design targets and produce deployable designs that fit within the allocated vFPGA and achieve the throughput target. 
The five Opus HLS sessions for Snappy illustrate this (\autoref{fig:big_graphic}): all designs are deployable, four of them at 4.0--4.3 GB/s on real English text and one at 5.1 GB/s. The designs behind these
numbers, however, differ in key architectural aspects (Table~\ref{tab:reproducability_microarchitecture}). All five build a
dataflow pipeline at an initiation interval of~1 that decodes headers
speculatively at every byte position, but they cut it into 4 to 9 processes, parse 16 or 64 and copy 16 to 64 bytes per cycle, bank the history differently, and thus occupy 25--57\% of the vFPGA's LUTs.

\begin{lessons}
\begin{learnbox}
    Reliability (\textbf{R3}) comes from the design of the loop in \sysnamebase, not from design memorization. Unbiased, external feedback (\textbf{R2}) and ranked design priorities (\textbf{R1}) help steer different designs to the same performance targets despite a vast design space. 
\end{learnbox}
\begin{openbox}
    Is the spread of designs wasted effort, or a search space to exploit? Does it make sense for complex kernels to have a conceptual performance modeling phase between spec and design session? 
\end{openbox}
\end{lessons}

\subsection{Using Open-Weight Models in \sysnamebase}
\label{subsec:open_weight_models}

With extensibility being one of the core principles of \sysnamebase (\textbf{R4}), we repeat the AES and Snappy tasks from \autoref{subsec:llm_ablation} with two recent open-weight models, DeepSeek V4.1 Flash and Kimi K3.1 Pro. Leveraging their native compatibility, we deploy them with Claude Code as the harness (further results on harness dependency are reported in \autoref{subsec:harness_model_dependency}). Of the 40 sessions, 26 delivered a deployable design, against 34 of 38 for Sonnet and Opus on the same tasks (\autoref{fig:openweight}). And while for AES 12 of the 15 working designs reach the targeted throughput of 4.16 GB/s, no session for Snappy exceeds even 0.81 GB/s, equivalent to 19\% of the target. Additionally, the open-weight models are not cheap by default: While DeepSeek generally stays below 1 USD per session, Kimi costs as much as Opus or even more. 
Investigating the designs written by the open-weight models, we observe two modes of failure. First, the models fail to anticipate the translation from code to hardware. For AES, 5 of 20 sessions fail (Claude: 1 of 20), although 19 of the 20 designs pass the functional check in simulation. The models misuse HLS scheduling, constraining latency instead of pipelining or advancing the kernel only every 2 to 8 clock cycles, which leaves three designs, one of them deployable, at 0.30--0.55$\times$ the throughput target. They also mispredict resources; synthesis maps more BRAM blocks than are available. Second, the models design solutions without a margin. Two RTL designs combine one pipelined lane with one iterative lane for 1.06--1.09 blocks per cycle, pass in simulation, and fall 0.3--3\% short on the FPGA. In contrast, Claude builds two full lanes from the same design card and reaches 1.83$\times$ the target, as shown in \autoref{fig:big_graphic} for the AES task.

\begin{lessons}
\begin{learnbox}
Open-weight models run in \sysnamebase unchanged and reach Claude's throughput on AES, but stay far below the target on Snappy. As of now, they don't seem to have the required level of capability for advanced hardware development. 
\end{learnbox}
\begin{openbox}
Can synthetic designs generated with \sysnamebase be successfully used to fine-tune a small open-weight model and thus help to reach the expected performance (\autoref{sec:conclusion})?
\end{openbox}
\end{lessons}

\subsection{Feature Ablation in \sysnamebase}
\label{subsec:feature_reduction}

This experiment aims to quantify the importance of the external tool calls and the additional information available to the design agent in \sysnamebase by iteratively removing access to them while observing the development steps in the harness: First, we remove the read access to the performance primer file with condensed best-practice concepts for digital design. In the next step, the access to explicit throughput feedback through \texttt{VERIFY} and \texttt{THROUGHPUT-ESTIMATE} calls is removed, requiring the agent to rely on internal measurements within the workspace. In a final ablation, we remove any feedback from the \texttt{VERIFY} call for the agent, leaving it essentially blind while figuring out correctness, performance and deployability. We let Sonnet 5.5 design a Snappy kernel for 4.16 GB/s throughput from the design card used in \autoref{subsec:llm_ablation} in HLS under these increasingly difficult conditions and observe the performance development throughout the design process (\autoref{fig:feature_reduction}): With full access to all features of \sysnamebase, the agent exhibits the expected iterative design process with a stepwise optimization toward the performance goal. Once the performance plateaus, the last \texttt{VERIFY} call is used to reduce the resource consumption as shown in the leaderboard table and required by \textbf{R1}. A similar stepwise improvement is realized without access to the performance primer, but the agent is not able to reach the throughput goal without external hints about effective digital design. The removal of any external throughput estimation leads to bigger problems: Under this limitation, the agent is not able to make meaningful progress after the initially accepted kernel. Even more critically, the internally throughput-optimized designs pass the resource tests of \texttt{VERIFY}, but are rejected by the final build gate for missing the timing target during place-and-route, so that the session falls back to its very first accepted kernel at roughly 1 GB/s measured throughput. This not only shows the effectiveness of the leaderboard ranking for guaranteeing a deployable design (\textbf{R1}), but also underlines the importance of external performance evaluation to avoid agent-driven misoptimization at the expense of design quality (\textbf{R2}). Without any feedback, the agent is only able to get a single \texttt{VERIFY} call accepted, also at roughly a quarter of the performance target. 

\begin{lessons}
\begin{learnbox}
    Both data-rich external feedback (\textbf{R2}) and hardware-specific expert knowledge are necessary for successful agentic design based on behavioral task descriptions (\textbf{R3}). 
\end{learnbox}
\begin{openbox}
    Fallback safety is required since reliable timing feedback is expensive in the actual loop. How can we improve the CAD toolchain to provide more efficient tools for agents to judge their architectural choices? 
\end{openbox}
\end{lessons}

\subsection{Harness and Model Dependency}
\label{subsec:harness_model_dependency}

\begin{figure}[t]
    \centering
    \includegraphics[width=\linewidth]{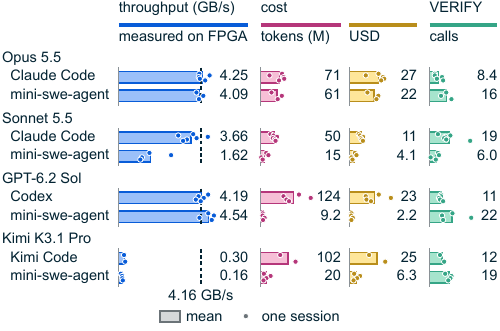}
    \caption{Comparison of multi-vendor LLMs in their native harnesses vs. mini-swe-agent implementing the same Snappy design card used in \autoref{subsec:llm_ablation} with HLS (33 sessions in total).}
    \label{fig:harness_dependency}
\end{figure}

\sysnamebase reaches its tools only as shell commands through the broker and calls
the models through the gateway, so any harness that runs shell commands can
drive it (\textbf{R4}). We test this on the signed Snappy design card of
\autoref{subsec:llm_ablation} with four LLMs, each in its vendor's harness and in
mini-swe-agent~\cite{mini_swe_agent, swe_agent}, a 100-line agent that acts only
through bash (\autoref{fig:harness_dependency}).

mini-swe-agent was cheaper for every LLM, and Opus~5.5 and GPT-6.2~Sol stayed
around the 4.16\,GB/s target in both harnesses. GPT-6.2~Sol built decompressors at
4.54\,GB/s for 2.2\,USD on average, against 4.19\,GB/s for 23\,USD in Codex; Opus
reached 4.09\,GB/s for 22\,USD, against 4.25\,GB/s for 27\,USD in Claude Code. Cache reads make up nearly 99\% of all tokens, so cost grows with the
number of model turns and the context each turn re-reads. Codex and Kimi Code took
501 and 800 turns per session, mini-swe-agent 85 and 128 (as counted by each
harness). Opus took about as many turns in both harnesses, but sent
20\% fewer tokens per turn in mini-swe-agent. \sysnamebase's design is what makes such a thin harness sufficient: \texttt{VERIFY}
runs synthesis and simulation outside the agent's context and returns a data-rich
verdict (\textbf{R2}, \autoref{subsec:feature_reduction}), so checking a design takes
a single shell command in any harness. In mini-swe-agent, Opus and GPT made about
twice as many of these calls as in their own harness. Recent studies of general
agent tasks report similar overhead for vendor harnesses~\cite{freehand}.

Sonnet~5.5 and Kimi~K3.1~Pro, in contrast, reached less throughput in mini-swe-agent
(1.62 vs.\ 3.66 and 0.16 vs.\ 0.30\,GB/s). Sonnet managed less work with the minimal harness: it called
\texttt{VERIFY} 6 times per session instead of 19, and thus realized less stepwise optimization. Kimi stayed
below 8\% of the target in either harness, so no harness made up for the model. This
is consistent with reports that the harness matters less as models get
stronger~\cite{coding_agent_behavior, terminal_bench} and that vendor harnesses still help lower-tier
models~\cite{freehand}. 

\begin{lessons}
\begin{learnbox}
    Any harness that runs shell commands can drive \sysnamebase (\textbf{R4}). Because the evaluation is external (\textbf{R2}), a minimal agent cuts the cost for top-of-the-line LLMs by 1.2--10$\times$ at equal performance.
\end{learnbox}
\begin{openbox}
    How can we further enhance tooling and built-in knowledge about the design space to unlock the potential of minimal harnesses for smaller models?
\end{openbox}
\end{lessons}

%% file: sections/06_related_work.tex
\section{Related Work}
Raising the level of abstraction for both software and hardware has always been at the center of systems research~\cite{sosp_old_abstractions, not_so_old_abstractions}, and has come into even sharper focus with the advent of capable AI agents that both use and act as novel abstractions for developers~\cite{abstractions_in_the_age_of_ai}. When analyzing the related work for \sysnamebase{}, we can thus examine the design space of abstractions from several different angles: 

\textit{Agentic loops for software and systems creation:} Starting from the insight that zero-shot prompting with stand-alone LLMs is insufficient for generating complex systems~\cite{zero_shot_limitations, swe_bench}, two parallel and intertwined paths emerged toward agentic development. Focused on depth-first algorithmic exploration, FunSearch~\cite{fun_search} paired an LLM with an automated, deterministic verifier inside an evolutionary framework for stepwise progress. Later work extended this paradigm into multi-phase empirical research pipelines~\cite{ai_scientist, alpha_evolve, shinka_evolve} and formalized automated discovery for systems research~\cite{barbarians_at_the_gate}. In parallel, another line of work modeled multi-agent collaboration after human engineering teams~\cite{chat_dev, meta_gpt, auto_dev} specifically to tackle repository-scale software generation.
Both research directions heavily rely on the classic systems idea of abstractions when giving development agents far-ranging access to tools~\cite{swe_agent} as part of coding harnesses~\cite{anthropic_harness_1, anthropic_harness_2, anthropic_harness_3, open_ai_harness_1}. Furthermore, these two trajectories have increasingly converged in practical deployments: in-depth, stepwise evolution has led to workload-specific, bespoke database systems~\cite{bespoke_olap, gen_db, jetstream}, while coordinated agent swarms enable the concept of \emph{code factories}~\cite{ai_software_factory, software_factory_formalization} that continuously rewrite and optimize large-scale systems. Consequently, the agentic runtime itself has become an object of systems research, with initial efforts beginning to formalize core abstractions for agentic execution loops~\cite{sky_discover}.

\textit{Tooling for FPGAs:} To make the notoriously difficult task of hardware engineering tractable, systems research has always transferred classic computer systems abstractions onto reconfigurable hardware. On the programming side, bridging the gap from low-level RTL to software-like productivity drove the evolution of High-Level Synthesis~\cite{programming_fpgas_survey, are_we_there_yet} and domain-specific dataflow frameworks~\cite{hls4ml, finn_1, finn_2, p4_fpga}. To support the widespread introduction of FPGAs in the cloud~\cite{fpga_hyperscale, fpga_cloud, fpga_datacenter_future}, systems research transferred the OS-like primitives for virtualization and resource arbitration to FPGAs in the form of shells~\cite{optimus_shell, ms_catapult, feniks_shell, amorph_os_shell, tapasco_shell, fos_shell, miliadis_shell, coyote_v1}, extending to cloud orchestration~\cite{harmonia_shell, apiary_shell} and finally leading to unified shells~\cite{coyote_v2} as the center of heterogeneous racks~\cite{ropeerto, roce_balboa, scenic}. 

\textit{AI-based hardware development:} Parallel to the revolution in the software space, recent years have seen a surge in applying LLMs to hardware design and FPGAs, spanning two main tiers: early efforts focused on direct translation to hardware description languages, catalyzed mostly by evaluation suites like VerilogEval~\cite{verilog_eval, verilog_eval_revisited} and RTLLM~\cite{RTLLM, open_RTLLM}. These were then used for testing specialized generation models~\cite{LLM_for_verilog, rtl_coder, qimeng_codev_r1}, models with domain-adapted weights~\cite{chip_nemo}, and HLS translation frameworks~\cite{c2hls, HLS-EVAL}. More recent studies introduce closed-loop verification and multi-agent orchestration~\cite{chip_chat, auto_chip, mage, verilog_coder, spec2rtl}, while also tackling physical constraints such as placement and timing closure~\cite{pact_timing_closure, latch_timing_closure}. Despite these advances, existing approaches remain bottlenecked by simpler evaluation tasks~\cite{FPGAgent}, simulation-only evaluation~\cite{ahrr, design_conductor} and reported difficulties with full system integration~\cite{FPGAgent, hsco_bench}. In contrast, \sysnamebase{} grounds agentic loops in the clean OS~\cite{coyote_v2} and network abstractions~\cite{scenic, roce_balboa} of modern datacenter FPGA shells, so that agents autonomously build accelerators that are verified against hidden cases and measured on real physical hardware.

%% file: sections/08_conclusion.tex
\section{Conclusion}
\label{sec:conclusion}
We presented \sysnamebase, an agentic loop that leverages the design abstractions of the Coyote~v2 shell for datacenter FPGAs to deploy and optimize data-processing accelerators based on natural-language descriptions. \sysnamebase embeds a multi-step specification and design process with well-defined deterministic tools for functional and performance testing into a strict isolation harness for reliable agentic operation. This democratizes access to custom accelerators for domain experts, following the trend of a \emph{new golden age for computer architecture}. At the same time, our study shows that research on abstractions -- such as FPGA shells and CAD tools -- is more important than ever for the efficient use of coding agents in the hardware space, while designs like \sysnamebase also open a rich new space for systems research in hardware-software co-design and customized application acceleration. 

In future work, we plan to leverage this and further economize \sysnamebase's design capabilities: learning from genetic algorithms, we plan to have multiple instances of design agents in \sysnamebase generating potential solutions in parallel, and then identify advantageous components of these and cross-combine them in a selection step. To keep the cost of such parallel agents low, we plan to use the current variant of \sysnamebase to generate a large number of working vFPGA kernels as training material for fine-tuning smaller LLMs that can then be hosted locally on in-house infrastructure for drastically reduced inference costs. 

%% file: sections/09_acknowledgments.tex
\section*{Acknowledgments}
We would like to thank AMD for the donation of the Heterogeneous Accelerated Compute Cluster (HACC) which was used for the development and testing of this project.

%% file: sample.bib
@article{golden_age_computer_architecture,
  author       = {John L. Hennessy and
                  David A. Patterson},
  title        = {A new golden age for computer architecture},
  journal      = {Commun. {ACM}},
  volume       = {62},
  number       = {2},
  pages        = {48--60},
  year         = {2019},
  url          = {https://doi.org/10.1145/3282307},
  doi          = {10.1145/3282307},
  bibsource    = {dblp computer science bibliography, https://dblp.org}
}

@article{tpu_datacenter,
author = {Jouppi, Norman P. and Young, Cliff and Patil, Nishant and Patterson, David and Agrawal, Gaurav and Bajwa, Raminder and Bates, Sarah and Bhatia, Suresh and Boden, Nan and Borchers, Al and Boyle, Rick and Cantin, Pierre-luc and Chao, Clifford and Clark, Chris and Coriell, Jeremy and Daley, Mike and Dau, Matt and Dean, Jeffrey and Gelb, Ben and Ghaemmaghami, Tara Vazir and Gottipati, Rajendra and Gulland, William and Hagmann, Robert and Ho, C. Richard and Hogberg, Doug and Hu, John and Hundt, Robert and Hurt, Dan and Ibarz, Julian and Jaffey, Aaron and Jaworski, Alek and Kaplan, Alexander and Khaitan, Harshit and Killebrew, Daniel and Koch, Andy and Kumar, Naveen and Lacy, Steve and Laudon, James and Law, James and Le, Diemthu and Leary, Chris and Liu, Zhuyuan and Lucke, Kyle and Lundin, Alan and MacKean, Gordon and Maggiore, Adriana and Mahony, Maire and Miller, Kieran and Nagarajan, Rahul and Narayanaswami, Ravi and Ni, Ray and Nix, Kathy and Norrie, Thomas and Omernick, Mark and Penukonda, Narayana and Phelps, Andy and Ross, Jonathan and Ross, Matt and Salek, Amir and Samadiani, Emad and Severn, Chris and Sizikov, Gregory and Snelham, Matthew and Souter, Jed and Steinberg, Dan and Swing, Andy and Tan, Mercedes and Thorson, Gregory and Tian, Bo and Toma, Horia and Tuttle, Erick and Vasudevan, Vijay and Walter, Richard and Wang, Walter and Wilcox, Eric and Yoon, Doe Hyun},
title = {In-Datacenter Performance Analysis of a Tensor Processing Unit},
year = {2017},
issue_date = {May 2017},
publisher = {Association for Computing Machinery},
address = {New York, NY, USA},
volume = {45},
number = {2},
issn = {0163-5964},
url = {https://doi.org/10.1145/3140659.3080246},
doi = {10.1145/3140659.3080246},
journal = {SIGARCH Comput. Archit. News},
month = jun,
pages = {1--12},
numpages = {12}
}

@inproceedings {gpu_datacenter,
author = {Wencong Xiao and Romil Bhardwaj and Ramachandran Ramjee and Muthian Sivathanu and Nipun Kwatra and Zhenhua Han and Pratyush Patel and Xuan Peng and Hanyu Zhao and Quanlu Zhang and Fan Yang and Lidong Zhou},
title = {Gandiva: Introspective Cluster Scheduling for Deep Learning},
booktitle = {13th USENIX Symposium on Operating Systems Design and Implementation (OSDI 18)},
year = {2018},
isbn = {978-1-939133-08-3},
address = {Carlsbad, CA},
pages = {595--610},
url = {https://www.usenix.org/conference/osdi18/presentation/xiao},
publisher = {USENIX Association},
month = oct
}

@inproceedings{fpga_datacenter_survey,
  title={{FPGAs} as hardware accelerators in data centers: A survey from the data centric perspective},
  author={Kamaraj, A and Kumar, Vijaya and Prasanth, P Vishnu and Dutta, Ritam and Roy, Bhaskar and Chakraborty, Prabal},
  booktitle={2024 2nd International Conference on Device Intelligence, Computing and Communication Technologies (DICCT)},
  pages={1--6},
  year={2024},
  organization={IEEE}
}

@article{fpga_datacenter_future,
  author       = {Christophe Bobda and
                  Joel Mandebi Mbongue and
                  Paul Chow and
                  Mohammad Ewais and
                  Naif Tarafdar and
                  Juan Camilo Vega and
                  Ken Eguro and
                  Dirk Koch and
                  Suranga Handagala and
                  Miriam Leeser and
                  Martin C. Herbordt and
                  Hafsah Shahzad and
                  H. Peter Hofstee and
                  Burkhard Ringlein and
                  Jakub Szefer and
                  Ahmed Sanaullah and
                  Russell Tessier},
  title        = {The Future of {FPGA} Acceleration in Datacenters and the Cloud},
  journal      = {{ACM} Trans. Reconfigurable Technol. Syst.},
  volume       = {15},
  number       = {3},
  pages        = {34:1--34:42},
  year         = {2022},
  url          = {https://doi.org/10.1145/3506713},
  doi          = {10.1145/3506713},
  bibsource    = {dblp computer science bibliography, https://dblp.org}
}

@article{fpga_cloud,
  author       = {Miriam Leeser and
                  Suranga Handagala and
                  Michael Zink},
  title        = {{FPGAs} in the Cloud},
  journal      = {Comput. Sci. Eng.},
  volume       = {23},
  number       = {6},
  pages        = {72--76},
  year         = {2021},
  url          = {https://doi.org/10.1109/MCSE.2021.3127288},
  doi          = {10.1109/MCSE.2021.3127288},
  bibsource    = {dblp computer science bibliography, https://dblp.org}
}

@misc{azureboost,
  author       = {{Microsoft}},
  title        = {Overview of {Azure Boost}},
  howpublished = {\url{https://learn.microsoft.com/en-us/azure/azure-boost/overview}},
  year         = {2026},
  note         = {Microsoft Learn. Accessed: 2026-11-08}
}

@inproceedings{fpga_fidas_security,
  author       = {Jian Chen and
                  Xiaoyu Zhang and
                  Tao Wang and
                  Ying Zhang and
                  Tao Chen and
                  Jiajun Chen and
                  Mingxu Xie and
                  Qiang Liu},
  editor       = {Valentina Salapura and
                  Mohamed Zahran and
                  Fred Chong and
                  Lingjia Tang},
  title        = {{Fidas}: fortifying the cloud via comprehensive {FPGA}-based offloading
                  for intrusion detection: industrial product},
  booktitle    = {{ISCA} '22: The 49th Annual International Symposium on Computer Architecture,
                  New York, New York, USA, June 18 - 22, 2022},
  pages        = {1029--1041},
  publisher    = {{ACM}},
  year         = {2022},
  url          = {https://doi.org/10.1145/3470496.3533043},
  doi          = {10.1145/3470496.3533043},
  bibsource    = {dblp computer science bibliography, https://dblp.org}
}

@misc{aws_aqua,
  author       = {Jeff Barr},
  title        = {{AQUA} (Advanced Query Accelerator) -- A Speed Boost for Your {Amazon Redshift} Queries},
  howpublished = {\url{https://aws.amazon.com/blogs/aws/new-aqua-advanced-query-accelerator-for-amazon-redshift/}},
  year         = {2021},
  month        = apr,
  day          = {14},
  note         = {AWS News Blog. Accessed: 2026-11-08}
}

@inproceedings{azure_networking,
  author       = {Daniel Firestone and
                  Andrew Putnam and
                  Sambhrama Mundkur and
                  Derek Chiou and
                  Alireza Dabagh and
                  Mike Andrewartha and
                  Hari Angepat and
                  Vivek Bhanu and
                  Adrian M. Caulfield and
                  Eric S. Chung and
                  Harish Kumar Chandrappa and
                  Somesh Chaturmohta and
                  Matt Humphrey and
                  Jack Lavier and
                  Norman Lam and
                  Fengfen Liu and
                  Kalin Ovtcharov and
                  Jitu Padhye and
                  Gautham Popuri and
                  Shachar Raindel and
                  Tejas Sapre and
                  Mark Shaw and
                  Gabriel Silva and
                  Madhan Sivakumar and
                  Nisheeth Srivastava and
                  Anshuman Verma and
                  Qasim Zuhair and
                  Deepak Bansal and
                  Doug Burger and
                  Kushagra Vaid and
                  David A. Maltz and
                  Albert G. Greenberg},
  editor       = {Sujata Banerjee and
                  Srinivasan Seshan},
  title        = {{Azure Accelerated Networking}: {SmartNICs} in the Public Cloud},
  booktitle    = {15th {USENIX} Symposium on Networked Systems Design and Implementation,
                  {NSDI} 2018, Renton, WA, USA, April 9-11, 2018},
  pages        = {51--66},
  publisher    = {{USENIX} Association},
  year         = {2018},
  url          = {https://www.usenix.org/conference/nsdi18/presentation/firestone},
  bibsource    = {dblp computer science bibliography, https://dblp.org}
}

@inproceedings{x_engine_fpga_database,
  author       = {Gui Huang and
                  Xuntao Cheng and
                  Jianying Wang and
                  Yujie Wang and
                  Dengcheng He and
                  Tieying Zhang and
                  Feifei Li and
                  Sheng Wang and
                  Wei Cao and
                  Qiang Li},
  editor       = {Peter Boncz and
                  Stefan Manegold and
                  Anastasia Ailamaki and
                  Amol Deshpande and
                  Tim Kraska},
  title        = {{X-Engine}: An Optimized Storage Engine for Large-scale E-commerce Transaction
                  Processing},
  booktitle    = {Proceedings of the 2019 International Conference on Management of
                  Data, {SIGMOD} Conference 2019, Amsterdam, The Netherlands, June 30
                  - July 5, 2019},
  pages        = {651--665},
  publisher    = {{ACM}},
  year         = {2019},
  url          = {https://doi.org/10.1145/3299869.3314041},
  doi          = {10.1145/3299869.3314041},
  bibsource    = {dblp computer science bibliography, https://dblp.org}
}

@inproceedings{faery_fpga_database,
  author       = {Chaoliang Zeng and
                  Layong Luo and
                  Qingsong Ning and
                  Yaodong Han and
                  Yuhang Jiang and
                  Ding Tang and
                  Zilong Wang and
                  Kai Chen and
                  Chuanxiong Guo},
  editor       = {Marcos K. Aguilera and
                  Hakim Weatherspoon},
  title        = {{FAERY:} An {FPGA}-accelerated Embedding-based Retrieval System},
  booktitle    = {16th {USENIX} Symposium on Operating Systems Design and Implementation,
                  {OSDI} 2022, Carlsbad, CA, USA, July 11-13, 2022},
  pages        = {841--856},
  publisher    = {{USENIX} Association},
  year         = {2022},
  url          = {https://www.usenix.org/conference/osdi22/presentation/zeng},
  bibsource    = {dblp computer science bibliography, https://dblp.org}
}

@article{non_relational_db_fpga,
  author       = {Jonas Dann and
                  Daniel Ritter and
                  Holger Fr{\"{o}}ning},
  title        = {Non-relational Databases on {FPGAs}: Survey, Design Decisions, Challenges},
  journal      = {{ACM} Comput. Surv.},
  volume       = {55},
  number       = {11},
  pages        = {225:1--225:37},
  year         = {2023},
  url          = {https://doi.org/10.1145/3568990},
  doi          = {10.1145/3568990},
  bibsource    = {dblp computer science bibliography, https://dblp.org}
}

@article{ms_brainwave_1,
  author       = {Eric S. Chung and
                  Jeremy Fowers and
                  Kalin Ovtcharov and
                  Michael Papamichael and
                  Adrian M. Caulfield and
                  Todd Massengill and
                  Ming Liu and
                  Daniel Lo and
                  Shlomi Alkalay and
                  Michael Haselman and
                  Maleen Abeydeera and
                  Logan Adams and
                  Hari Angepat and
                  Christian Boehn and
                  Derek Chiou and
                  Oren Firestein and
                  Alessandro Forin and
                  Kang Su Gatlin and
                  Mahdi Ghandi and
                  Stephen Heil and
                  Kyle Holohan and
                  Ahmad El Husseini and
                  Tam{\'{a}}s Juh{\'{a}}sz and
                  Kara Kagi and
                  Ratna Kovvuri and
                  Sitaram Lanka and
                  Friedel van Megen and
                  Dima Mukhortov and
                  Prerak Patel and
                  Brandon Perez and
                  Amanda Rapsang and
                  Steven K. Reinhardt and
                  Bita Rouhani and
                  Adam Sapek and
                  Raja Seera and
                  Sangeetha Shekar and
                  Balaji Sridharan and
                  Gabriel Weisz and
                  Lisa Woods and
                  Phillip Yi Xiao and
                  Dan Zhang and
                  Ritchie Zhao and
                  Doug Burger},
  title        = {Serving {DNNs} in Real Time at Datacenter Scale with {Project Brainwave}},
  journal      = {{IEEE} Micro},
  volume       = {38},
  number       = {2},
  pages        = {8--20},
  year         = {2018},
  url          = {https://doi.org/10.1109/MM.2018.022071131},
  doi          = {10.1109/MM.2018.022071131},
  bibsource    = {dblp computer science bibliography, https://dblp.org}
}

@inproceedings{ms_brainwave_2,
  author       = {Jeremy Fowers and
                  Kalin Ovtcharov and
                  Michael Papamichael and
                  Todd Massengill and
                  Ming Liu and
                  Daniel Lo and
                  Shlomi Alkalay and
                  Michael Haselman and
                  Logan Adams and
                  Mahdi Ghandi and
                  Stephen Heil and
                  Prerak Patel and
                  Adam Sapek and
                  Gabriel Weisz and
                  Lisa Woods and
                  Sitaram Lanka and
                  Steven K. Reinhardt and
                  Adrian M. Caulfield and
                  Eric S. Chung and
                  Doug Burger},
  editor       = {Murali Annavaram and
                  Timothy Mark Pinkston and
                  Babak Falsafi},
  title        = {A Configurable Cloud-Scale {DNN} Processor for Real-Time {AI}},
  booktitle    = {45th {ACM/IEEE} Annual International Symposium on Computer Architecture,
                  {ISCA} 2018, Los Angeles, CA, USA, June 1-6, 2018},
  pages        = {1--14},
  publisher    = {{IEEE} Computer Society},
  year         = {2018},
  url          = {https://doi.org/10.1109/ISCA.2018.00012},
  doi          = {10.1109/ISCA.2018.00012},
  bibsource    = {dblp computer science bibliography, https://dblp.org}
}

@inproceedings{kunlun_fpga_processor,
  author       = {Jian Ouyang and
                  Mijung Noh and
                  Yong Wang and
                  Wei Qi and
                  Yin Ma and
                  Canghai Gu and
                  SoonGon Kim and
                  Ki{-}il Hong and
                  Wang{-}Keun Bae and
                  Zhibiao Zhao and
                  Jing Wang and
                  Peng Wu and
                  Xiaozhang Gong and
                  Jiaxin Shi and
                  Hefei Zhu and
                  Xueliang Du},
  title        = {{Baidu Kunlun} An {AI} processor for diversified workloads},
  booktitle    = {{IEEE} Hot Chips 32 Symposium, {HCS} 2020, Palo Alto, CA, USA, August
                  16-18, 2020},
  pages        = {1--18},
  publisher    = {{IEEE}},
  year         = {2020},
  url          = {https://doi.org/10.1109/HCS49909.2020.9220641},
  doi          = {10.1109/HCS49909.2020.9220641},
  bibsource    = {dblp computer science bibliography, https://dblp.org}
}

@misc{aws_genetic_workloads_1,
  author       = {Manu Pillai and Gabriel Hernandez and Heejoon Jo and Joe Warren and Natalia Jimenez and Marissa Powers and Sean O'Dell and Shyamal Mehtalia},
  title        = {Evaluating Next-Generation Cloud Compute for Large-Scale Genomic Processing},
  howpublished = {\url{https://aws.amazon.com/blogs/hpc/evaluating-next-generation-cloud-compute-for-large-scale-genomic-processing/}},
  year         = {2026},
  month        = jan,
  day          = {20},
  note         = {AWS High Performance Computing Blog. Accessed: 2026-11-08}
}

@misc{aws_genetic_workloads_2,
  author       = {Eric Allen and Mark Azadpour and Deepthi Shankar and Olivia Choudhury and Shyamal Mehtalia},
  title        = {Enabling Rapid Genomic and Multiomic Data Analysis with {Illumina DRAGEN} v4.4 on {Amazon EC2 F2} Instances},
  howpublished = {\url{https://aws.amazon.com/blogs/hpc/enabling-rapid-genomic-and-multiomic-data-analysis-with-illumina-dragen-v4-4-on-amazon-ec2-f2-instances/}},
  year         = {2025},
  month        = jul,
  day          = {15},
  note         = {AWS High Performance Computing Blog. Accessed: 2026-11-08}
}

@inproceedings{sosp_old_abstractions,
  author       = {Butler W. Lampson},
  editor       = {Jerome H. Saltzer and
                  Roy Levin and
                  David D. Redell},
  title        = {Hints for Computer System Design},
  booktitle    = {Proceedings of the Ninth {ACM} Symposium on Operating System Principles,
                  {SOSP} 1983, Bretton Woods, New Hampshire, USA, October 10-13, 1983},
  pages        = {33--48},
  publisher    = {{ACM}},
  year         = {1983},
  url          = {https://doi.org/10.1145/800217.806614},
  doi          = {10.1145/800217.806614},
  bibsource    = {dblp computer science bibliography, https://dblp.org}
}

@article{not_so_old_abstractions,
  author       = {David Lorge Parnas},
  title        = {On the Criteria To Be Used in Decomposing Systems into Modules},
  journal      = {Commun. {ACM}},
  volume       = {15},
  number       = {12},
  pages        = {1053--1058},
  year         = {1972},
  url          = {https://doi.org/10.1145/361598.361623},
  doi          = {10.1145/361598.361623}
}

@article{abstractions_in_the_age_of_ai,
  author       = {Ian T. Foster},
  title        = {Agency as a New Organizing Abstraction for Computer Science},
  journal      = {Commun. {ACM}},
  volume       = {69},
  number       = {11},
  pages        = {14--17},
  year         = {2026},
  url          = {https://doi.org/10.1145/3806060},
  doi          = {10.1145/3806060},
  bibsource    = {dblp computer science bibliography, https://dblp.org}
}

@misc{anthropic_harness_1,
  author       = {Schluntz, Erik and Zhang, Barry},
  title        = {Building Effective Agents},
  howpublished = {\url{https://www.anthropic.com/research/building-effective-agents}},
  note         = {Anthropic Engineering Blog},
  year         = {2024},
  month        = dec
}

@misc{anthropic_harness_2,
  author       = {Young, Justin},
  title        = {Effective Harnesses for Long-Running Agents},
  howpublished = {\url{https://www.anthropic.com/research/effective-harnesses-for-long-running-agents}},
  note         = {Anthropic Engineering Blog},
  year         = {2025},
  month        = nov
}

@misc{open_ai_harness_1,
  author       = {Lopopolo, Ryan},
  title        = {Harness Engineering: Leveraging {Codex} in an Agent-First World},
  howpublished = {\url{https://openai.com/index/harness-engineering/}},
  note         = {OpenAI Engineering Blog},
  year         = {2026},
  month        = feb
}

@misc{anthropic_harness_3,
  author       = {Rajasekaran, Prithvi},
  title        = {Harness Design for Long-Running Application Development},
  howpublished = {\url{https://www.anthropic.com/research/harness-design-long-running-apps}},
  note         = {Anthropic Engineering Blog},
  year         = {2026},
  month        = mar
}

@article{zero_shot_limitations,
  author       = {Mark Chen and
                  Jerry Tworek and
                  Heewoo Jun and
                  Qiming Yuan and
                  Henrique Pond{\'{e}} de Oliveira Pinto and
                  Jared Kaplan and
                  Harri Edwards and
                  Yuri Burda and
                  Nicholas Joseph and
                  Greg Brockman and
                  Alex Ray and
                  Raul Puri and
                  Gretchen Krueger and
                  Michael Petrov and
                  Heidy Khlaaf and
                  Girish Sastry and
                  Pamela Mishkin and
                  Brooke Chan and
                  Scott Gray and
                  Nick Ryder and
                  Mikhail Pavlov and
                  Alethea Power and
                  Lukasz Kaiser and
                  Mohammad Bavarian and
                  Clemens Winter and
                  Philippe Tillet and
                  Felipe Petroski Such and
                  Dave Cummings and
                  Matthias Plappert and
                  Fotios Chantzis and
                  Elizabeth Barnes and
                  Ariel Herbert{-}Voss and
                  William Hebgen Guss and
                  Alex Nichol and
                  Alex Paino and
                  Nikolas Tezak and
                  Jie Tang and
                  Igor Babuschkin and
                  Suchir Balaji and
                  Shantanu Jain and
                  William Saunders and
                  Christopher Hesse and
                  Andrew N. Carr and
                  Jan Leike and
                  Joshua Achiam and
                  Vedant Misra and
                  Evan Morikawa and
                  Alec Radford and
                  Matthew Knight and
                  Miles Brundage and
                  Mira Murati and
                  Katie Mayer and
                  Peter Welinder and
                  Bob McGrew and
                  Dario Amodei and
                  Sam McCandlish and
                  Ilya Sutskever and
                  Wojciech Zaremba},
  title        = {Evaluating Large Language Models Trained on Code},
  journal      = {CoRR},
  volume       = {abs/2107.03374},
  year         = {2021},
  url          = {https://doi.org/10.48550/arXiv.2107.03374},
  doi          = {10.48550/ARXIV.2107.03374},
  eprinttype   = {arXiv},
  eprint       = {2107.03374},
  bibsource    = {dblp computer science bibliography, https://dblp.org}
}

@inproceedings{coyote_v1,
  author       = {Dario Korolija and
                  Timothy Roscoe and
                  Gustavo Alonso},
  title        = {Do {OS} abstractions make sense on {FPGAs}?},
  booktitle    = {14th {USENIX} Symposium on Operating Systems Design and Implementation,
                  {OSDI} 2020, Virtual Event, November 4-6, 2020},
  pages        = {991--1010},
  publisher    = {{USENIX} Association},
  year         = {2020},
  url          = {https://www.usenix.org/conference/osdi20/presentation/roscoe},
  bibsource    = {dblp computer science bibliography, https://dblp.org}
}

@inproceedings{coyote_v2,
  author       = {Benjamin Ramhorst and
                  Dario Korolija and
                  Maximilian Jakob Heer and
                  Jonas Dann and
                  Luhao Liu and
                  Gustavo Alonso},
  editor       = {Youjip Won and
                  Youngjin Kwon and
                  Ding Yuan and
                  Rebecca Isaacs},
  title        = {{Coyote v2}: Raising the Level of Abstraction for Data Center {FPGAs}},
  booktitle    = {Proceedings of the {ACM} {SIGOPS} 31st Symposium on Operating Systems
                  Principles, {SOSP} 2025, Lotte Hotel World, Seoul, Republic of Korea,
                  October 13-16, 2025},
  pages        = {639--654},
  publisher    = {{ACM}},
  year         = {2025},
  url          = {https://doi.org/10.1145/3731569.3764845},
  doi          = {10.1145/3731569.3764845},
  bibsource    = {dblp computer science bibliography, https://dblp.org}
}

@inproceedings{roce_balboa,
  author       = {Maximilian Jakob Heer and
                  Benjamin Ramhorst and
                  Yu Zhu and
                  Luhao Liu and
                  Zhiyi Hu and
                  Jonas Dann and
                  Gustavo Alonso},
  editor       = {Eddie Kohler and
                  Amar Phanishayee},
  title        = {{RoCE} {BALBOA:} Service-Enhanced {RDMA} Offload Engine for Data Center
                  {SmartNICs}},
  booktitle    = {20th {USENIX} Symposium on Operating Systems Design and Implementation,
                  {OSDI} 2026, Seattle, WA, USA, July 13-15, 2026},
  pages        = {1495--1512},
  publisher    = {{USENIX} Association},
  year         = {2026},
  url          = {https://www.usenix.org/conference/osdi26/presentation/heer},
  bibsource    = {dblp computer science bibliography, https://dblp.org}
}

@inproceedings{ropeerto,
  author       = {Marco Venere and
                  Giuseppe Sorrentino and
                  Benjamin Ramhorst and
                  Maximilian Jakob Heer and
                  Lucian Petrica and
                  Dario Korolija and
                  Marco D. Santambrogio and
                  Davide Conficconi and
                  Gustavo Alonso and
                  Kenneth O'Brien},
  editor       = {Antonio Barbalace and
                  Luo Mai and
                  Roxana Geambasu and
                  Peter R. Pietzuch},
  title        = {{RoPeerTo}: {A} Datacenter-Scale Architecture for Peer-To-Peer {DMA}
                  between {GPUs} and {FPGAs}},
  booktitle    = {Proceedings of the 21st European Conference on Computer Systems, EuroSys
                  2026, McEwan Hall/The University of Edinburgh, Edinburgh, Scotland,
                  UK, April 27-30, 2026},
  pages        = {1829--1846},
  publisher    = {{ACM}},
  year         = {2026},
  url          = {https://doi.org/10.1145/3767295.3803620},
  doi          = {10.1145/3767295.3803620},
  bibsource    = {dblp computer science bibliography, https://dblp.org}
}

@inproceedings{shinano,
  author       = {Luhao Liu and
                  Maximilian Jakob Heer and
                  Takahiro Shinagawa and
                  Gustavo Alonso},
  title        = {Shinano: {A} Heterogeneous Application-Specific {TLB} Architecture
                  for Streaming Accelerators},
  booktitle    = {Proceedings of the 3rd Workshop on Disruptive Memory Systems, {DIMES}
                  2025, Seoul, Republic of Korea, October 13-16, 2025},
  pages        = {37--44},
  publisher    = {{ACM}},
  year         = {2025},
  url          = {https://doi.org/10.1145/3764862.3768176},
  doi          = {10.1145/3764862.3768176},
  bibsource    = {dblp computer science bibliography, https://dblp.org}
}

@article{scenic,
  author       = {Benjamin Ramhorst and
                  Maximilian Jakob Heer and
                  Luhao Liu and
                  Heejae Kim and
                  Jonas Dann and
                  Jin{-}Soo Kim and
                  Gustavo Alonso},
  title        = {{SCENIC:} Stream Computation-Enhanced {SmartNIC}},
  journal      = {CoRR},
  volume       = {abs/2604.15128},
  year         = {2026},
  url          = {https://doi.org/10.48550/arXiv.2604.15128},
  doi          = {10.48550/ARXIV.2604.15128},
  eprinttype   = {arXiv},
  eprint       = {2604.15128},
  bibsource    = {dblp computer science bibliography, https://dblp.org}
}

@article{oasis_fpga_database,
  author       = {Jonas Dann and
                  Luca Tagliavini and
                  Gustavo Alonso},
  title        = {Oasis: Hiding the Cost of Querying {Parquet} Files in the Datapath},
  journal      = {CoRR},
  volume       = {abs/2608.02268},
  year         = {2026},
  url          = {https://doi.org/10.48550/arXiv.2608.02268},
  doi          = {10.48550/ARXIV.2608.02268},
  eprinttype   = {arXiv},
  eprint       = {2608.02268},
  bibsource    = {dblp computer science bibliography, https://dblp.org}
}

@article{ms_catapult,
  author       = {Andrew Putnam and
                  Adrian M. Caulfield and
                  Eric S. Chung and
                  Derek Chiou and
                  Kypros Constantinides and
                  John Demme and
                  Hadi Esmaeilzadeh and
                  Jeremy Fowers and
                  Gopi Prashanth Gopal and
                  Jan Gray and
                  Michael Haselman and
                  Scott Hauck and
                  Stephen Heil and
                  Amir Hormati and
                  Joo{-}Young Kim and
                  Sitaram Lanka and
                  James R. Larus and
                  Eric Peterson and
                  Simon Pope and
                  Aaron Smith and
                  Jason Thong and
                  Phillip Yi Xiao and
                  Doug Burger},
  title        = {A reconfigurable fabric for accelerating large-scale datacenter services},
  journal      = {Commun. {ACM}},
  volume       = {59},
  number       = {11},
  pages        = {114--122},
  year         = {2016},
  url          = {https://doi.org/10.1145/2996868},
  doi          = {10.1145/2996868},
  bibsource    = {dblp computer science bibliography, https://dblp.org}
}

@inproceedings{feniks_shell,
  author       = {Jiansong Zhang and
                  Yongqiang Xiong and
                  Ningyi Xu and
                  Ran Shu and
                  Bojie Li and
                  Peng Cheng and
                  Guo Chen and
                  Thomas Moscibroda},
  title        = {The {Feniks} {FPGA} Operating System for Cloud Computing},
  booktitle    = {Proceedings of the 8th Asia-Pacific Workshop on Systems, Mumbai, India,
                  September 2, 2017},
  pages        = {22:1--22:7},
  publisher    = {{ACM}},
  year         = {2017},
  url          = {https://doi.org/10.1145/3124680.3124743},
  doi          = {10.1145/3124680.3124743},
  bibsource    = {dblp computer science bibliography, https://dblp.org}
}

@inproceedings{amorph_os_shell,
  author       = {Ahmed Khawaja and
                  Joshua Landgraf and
                  Rohith Prakash and
                  Michael Wei and
                  Eric Schkufza and
                  Christopher J. Rossbach},
  editor       = {Andrea C. Arpaci{-}Dusseau and
                  Geoff Voelker},
  title        = {Sharing, Protection, and Compatibility for Reconfigurable Fabric with
                  {AmorphOS}},
  booktitle    = {13th {USENIX} Symposium on Operating Systems Design and Implementation,
                  {OSDI} 2018, Carlsbad, CA, USA, October 8-10, 2018},
  pages        = {107--127},
  publisher    = {{USENIX} Association},
  year         = {2018},
  url          = {https://www.usenix.org/conference/osdi18/presentation/khawaja},
  bibsource    = {dblp computer science bibliography, https://dblp.org}
}

@inproceedings{optimus_shell,
  author       = {Jiacheng Ma and
                  Gefei Zuo and
                  Kevin Loughlin and
                  Xiaohe Cheng and
                  Yanqiang Liu and
                  Abel Mulugeta Eneyew and
                  Zhengwei Qi and
                  Baris Kasikci},
  title        = {A Hypervisor for Shared-Memory {FPGA} Platforms},
  booktitle    = {{ASPLOS} '20: Architectural Support for Programming Languages and
                  Operating Systems, Lausanne, Switzerland, March 16-20, 2020},
  pages        = {827--844},
  publisher    = {{ACM}},
  year         = {2020},
  url          = {https://doi.org/10.1145/3373376.3378482},
  doi          = {10.1145/3373376.3378482}
}

@article{fos_shell,
  author       = {Anuj Vaishnav and
                  Khoa Dang Pham and
                  Joseph Powell and
                  Dirk Koch},
  title        = {{FOS:} {A} Modular {FPGA} Operating System for Dynamic Workloads},
  journal      = {{ACM} Trans. Reconfigurable Technol. Syst.},
  volume       = {13},
  number       = {4},
  pages        = {20:1--20:28},
  year         = {2020},
  url          = {https://doi.org/10.1145/3405794},
  doi          = {10.1145/3405794},
  bibsource    = {dblp computer science bibliography, https://dblp.org}
}

@inproceedings{tapasco_shell,
  author       = {Jens Korinth and
                  Jaco A. Hofmann and
                  Carsten Heinz and
                  Andreas Koch},
  editor       = {Christian Hochberger and
                  Brent Nelson and
                  Andreas Koch and
                  Roger F. Woods and
                  Pedro C. Diniz},
  title        = {The {TaPaSCo} Open-Source Toolflow for the Automated Composition of
                  Task-Based Parallel Reconfigurable Computing Systems},
  booktitle    = {Applied Reconfigurable Computing - 15th International Symposium, {ARC}
                  2019, Darmstadt, Germany, April 9-11, 2019, Proceedings},
  series       = {Lecture Notes in Computer Science},
  volume       = {11444},
  pages        = {214--229},
  publisher    = {Springer},
  year         = {2019},
  url          = {https://doi.org/10.1007/978-3-030-17227-5\_16},
  doi          = {10.1007/978-3-030-17227-5\_16},
  bibsource    = {dblp computer science bibliography, https://dblp.org}
}

@article{miliadis_shell,
  author       = {Panagiotis Miliadis and
                  Dimitris Theodoropoulos and
                  Dionisios N. Pnevmatikatos and
                  Nectarios Koziris},
  title        = {Architectural Support for Sharing, Isolating and Virtualizing {FPGA}
                  Resources},
  journal      = {{ACM} Trans. Archit. Code Optim.},
  volume       = {21},
  number       = {2},
  pages        = {33:1--33:26},
  year         = {2024},
  url          = {https://doi.org/10.1145/3648475},
  doi          = {10.1145/3648475},
  bibsource    = {dblp computer science bibliography, https://dblp.org}
}

@inproceedings{harmonia_shell,
  author       = {Luyang Li and
                  Heng Pan and
                  Xinchen Wan and
                  Kai Lv and
                  Zilong Wang and
                  Qian Zhao and
                  Feng Ning and
                  Qingsong Ning and
                  Shideng Zhang and
                  Zhenyu Li and
                  Layong Luo and
                  Gaogang Xie},
  editor       = {Lieven Eeckhout and
                  Georgios Smaragdakis and
                  Katai Liang and
                  Adrian Sampson and
                  Martha A. Kim and
                  Christopher J. Rossbach},
  title        = {Harmonia: {A} Unified Framework for Heterogeneous {FPGA} Acceleration
                  in the Cloud},
  booktitle    = {Proceedings of the 30th {ACM} International Conference on Architectural
                  Support for Programming Languages and Operating Systems, Volume 2,
                  {ASPLOS} 2025, Rotterdam, Netherlands, 30 March 2025 - 3 April 2025},
  pages        = {498--514},
  publisher    = {{ACM}},
  year         = {2025},
  url          = {https://doi.org/10.1145/3676641.3716259},
  doi          = {10.1145/3676641.3716259},
  bibsource    = {dblp computer science bibliography, https://dblp.org}
}

@inproceedings{apiary_shell,
  author       = {Katie Lim and
                  Matthew Giordano and
                  Irene Zhang and
                  Baris Kasikci and
                  Thomas E. Anderson},
  title        = {Apiary: An {OS} for the Modern {FPGA}},
  booktitle    = {Proceedings of the 2025 Workshop on Hot Topics in Operating Systems,
                  HotOS 2025, Banff, AB, Canada, May 14-16, 2025},
  pages        = {103--110},
  publisher    = {{ACM}},
  year         = {2025},
  url          = {https://doi.org/10.1145/3713082.3730385},
  doi          = {10.1145/3713082.3730385},
  bibsource    = {dblp computer science bibliography, https://dblp.org}
}

@article{programming_fpgas_survey,
  author       = {Emanuele Del Sozzo and
                  Davide Conficconi and
                  Alberto Zeni and
                  Mirko Salaris and
                  Donatella Sciuto and
                  Marco D. Santambrogio},
  title        = {Pushing the Level of Abstraction of Digital System Design: {A} Survey
                  on How to Program {FPGAs}},
  journal      = {{ACM} Comput. Surv.},
  volume       = {55},
  number       = {5},
  pages        = {106:1--106:48},
  year         = {2023},
  url          = {https://doi.org/10.1145/3532989},
  doi          = {10.1145/3532989},
  bibsource    = {dblp computer science bibliography, https://dblp.org}
}

@article{are_we_there_yet,
  author       = {Sakari Lahti and
                  Panu Sjovall and
                  Jarno Vanne and
                  Timo D. H{\"{a}}m{\"{a}}l{\"{a}}inen},
  title        = {Are We There Yet? {A} Study on the State of High-Level Synthesis},
  journal      = {{IEEE} Trans. Comput. Aided Des. Integr. Circuits Syst.},
  volume       = {38},
  number       = {5},
  pages        = {898--911},
  year         = {2019},
  url          = {https://doi.org/10.1109/TCAD.2018.2834439},
  doi          = {10.1109/TCAD.2018.2834439},
  bibsource    = {dblp computer science bibliography, https://dblp.org}
}

@article{hls4ml,
  author       = {Jan{-}Frederik Schulte and
                  Benjamin Ramhorst and
                  Chang Sun and
                  Jovan Mitrevski and
                  Nicol{\`{o}} Ghielmetti and
                  Enrico Lupi and
                  Dimitrios Danopoulos and
                  Vladimir Loncar and
                  Javier M. Duarte and
                  David Burnette and
                  Lauri Laatu and
                  Stylianos Tzelepis and
                  Konstantinos Axiotis and
                  Quentin Berthet and
                  Haoyan Wang and
                  Paul White and
                  Suleyman Demirsoy and
                  Marco Colombo and
                  Thea Klaeboe Aarrestad and
                  Sioni Summers and
                  Maurizio Pierini and
                  Giuseppe Di Guglielmo and
                  Jennifer Ngadiuba and
                  Javier Campos and
                  Benjamin Hawks and
                  Abhijith Gandrakota and
                  Farah Fahim and
                  Nhan Tran and
                  George A. Constantinides and
                  Zhiqiang Que and
                  Wayne Luk and
                  Alexander D. Tapper and
                  Duc Hoang and
                  Noah Paladino and
                  Philip C. Harris and
                  Bo{-}Cheng Lai and
                  Manuel Valentin and
                  Ryan Forelli and
                  Seda Ogrenci and
                  Lino Gerlach and
                  Rian Brooks Flynn and
                  Mia Liu and
                  Daniel Diaz and
                  Elham E Khoda and
                  Melissa Quinnan and
                  Russell Solares and
                  Santosh Parajuli and
                  Mark S. Neubauer and
                  Christian Herwig and
                  Ho Fung Tsoi and
                  Dylan S. Rankin and
                  Shih{-}Chieh Hsu and
                  Scott Hauck},
  title        = {hls4ml: {A} Flexible, Open Source Platform for Deep Learning Acceleration
                  on Reconfigurable Hardware},
  journal      = {{ACM} Trans. Reconfigurable Technol. Syst.},
  volume       = {19},
  number       = {2},
  pages        = {19:1--19:35},
  year         = {2026},
  url          = {https://doi.org/10.1145/3801979},
  doi          = {10.1145/3801979},
  bibsource    = {dblp computer science bibliography, https://dblp.org}
}

@article{finn_1,
  title={{FINN-R}: An End-to-End Deep-Learning Framework for Fast Exploration of Quantized Neural Networks},
  author={Blott, Michaela and Preu{\ss}er, Thomas B. and Fraser, Nicholas J. and Gambardella, Giulio and O'Brien, Kenneth and Umuroglu, Yaman and Leeser, Miriam and Vissers, Kees},
  journal={{ACM} Trans. Reconfigurable Technol. Syst.},
  volume={11},
  number={3},
  pages={16:1--16:23},
  year={2018},
  url={https://doi.org/10.1145/3242897},
  doi={10.1145/3242897}
}

@inproceedings{finn_2,
author = {Umuroglu, Yaman and Fraser, Nicholas J. and Gambardella, Giulio and Blott, Michaela and Leong, Philip and Jahre, Magnus and Vissers, Kees},
title = {{FINN}: A Framework for Fast, Scalable Binarized Neural Network Inference},
booktitle = {Proceedings of the 2017 ACM/SIGDA International Symposium on Field-Programmable Gate Arrays},
series = {FPGA '17},
year = {2017},
pages = {65--74},
publisher = {ACM}
}

@inproceedings{p4_fpga,
  author       = {Han Wang and
                  Robert Soul{\'{e}} and
                  Huynh Tu Dang and
                  Ki Suh Lee and
                  Vishal Shrivastav and
                  Nate Foster and
                  Hakim Weatherspoon},
  title        = {{P4FPGA:} {A} Rapid Prototyping Framework for {P4}},
  booktitle    = {Proceedings of the Symposium on {SDN} Research, {SOSR} 2017, Santa
                  Clara, CA, USA, April 3-4, 2017},
  pages        = {122--135},
  publisher    = {{ACM}},
  year         = {2017},
  url          = {https://doi.org/10.1145/3050220.3050234},
  doi          = {10.1145/3050220.3050234},
  bibsource    = {dblp computer science bibliography, https://dblp.org}
}

@inproceedings{fpga_hyperscale,
  author       = {Rob Rydberg and
                  Madison N. Emas and
                  John Demme and
                  Ana Ibarra and
                  Kara Kagi and
                  Brandon Klouchek and
                  Abhijeet Lawande and
                  Todd Massengill and
                  David J. Powers and
                  Andrew Putnam},
  editor       = {Jing Li and
                  Grace Zgheib},
  title        = {Hyperscale {FPGA} Engineering Systems at {Microsoft}},
  booktitle    = {Proceedings of the 2026 {ACM/SIGDA} International Symposium on Field
                  Programmable Gate Arrays, {FPGA} 2026, Seaside, CA, USA, February
                  22-24, 2026},
  pages        = {147--157},
  publisher    = {{ACM}},
  year         = {2026},
  url          = {https://doi.org/10.1145/3748173.3779203},
  doi          = {10.1145/3748173.3779203},
  bibsource    = {dblp computer science bibliography, https://dblp.org}
}

@inproceedings{swe_agent,
  author       = {John Yang and
                  Carlos E. Jimenez and
                  Alexander Wettig and
                  Kilian Lieret and
                  Shunyu Yao and
                  Karthik Narasimhan and
                  Ofir Press},
  editor       = {Amir Globersons and
                  Lester Mackey and
                  Danielle Belgrave and
                  Angela Fan and
                  Ulrich Paquet and
                  Jakub M. Tomczak and
                  Cheng Zhang},
  title        = {{SWE-agent}: Agent-Computer Interfaces Enable Automated Software Engineering},
  booktitle    = {Advances in Neural Information Processing Systems 37: Annual Conference
                  on Neural Information Processing Systems 2024, NeurIPS 2024, Vancouver,
                  BC, Canada, December 10 - 15, 2024},
  year         = {2024},
  url          = {http://papers.nips.cc/paper\_files/paper/2024/hash/5a7c947568c1b1328ccc5230172e1e7c-Abstract-Conference.html},
  bibsource    = {dblp computer science bibliography, https://dblp.org}
}

@inproceedings{swe_bench,
  author       = {Carlos E. Jimenez and
                  John Yang and
                  Alexander Wettig and
                  Shunyu Yao and
                  Kexin Pei and
                  Ofir Press and
                  Karthik R. Narasimhan},
  title        = {{SWE-bench}: Can Language Models Resolve Real-world {GitHub} Issues?},
  booktitle    = {The Twelfth International Conference on Learning Representations,
                  {ICLR} 2024, Vienna, Austria, May 7-11, 2024},
  publisher    = {OpenReview.net},
  year         = {2024},
  url          = {https://openreview.net/forum?id=VTF8yNQM66},
  bibsource    = {dblp computer science bibliography, https://dblp.org}
}

@inproceedings{chat_dev,
  author       = {Chen Qian and
                  Wei Liu and
                  Hongzhang Liu and
                  Nuo Chen and
                  Yufan Dang and
                  Jiahao Li and
                  Cheng Yang and
                  Weize Chen and
                  Yusheng Su and
                  Xin Cong and
                  Juyuan Xu and
                  Dahai Li and
                  Zhiyuan Liu and
                  Maosong Sun},
  editor       = {Lun{-}Wei Ku and
                  Andre Martins and
                  Vivek Srikumar},
  title        = {{ChatDev}: Communicative Agents for Software Development},
  booktitle    = {Proceedings of the 62nd Annual Meeting of the Association for Computational
                  Linguistics (Volume 1: Long Papers), {ACL} 2024, Bangkok, Thailand,
                  August 11-16, 2024},
  pages        = {15174--15186},
  publisher    = {Association for Computational Linguistics},
  year         = {2024},
  url          = {https://doi.org/10.18653/v1/2024.acl-long.810},
  doi          = {10.18653/V1/2024.ACL-LONG.810},
  bibsource    = {dblp computer science bibliography, https://dblp.org}
}

@inproceedings{meta_gpt,
  author       = {Sirui Hong and
                  Mingchen Zhuge and
                  Jonathan Chen and
                  Xiawu Zheng and
                  Yuheng Cheng and
                  Jinlin Wang and
                  Ceyao Zhang and
                  Zili Wang and
                  Steven Ka Shing Yau and
                  Zijuan Lin and
                  Liyang Zhou and
                  Chenyu Ran and
                  Lingfeng Xiao and
                  Chenglin Wu and
                  J{\"{u}}rgen Schmidhuber},
  title        = {{MetaGPT}: Meta Programming for {A} Multi-Agent Collaborative Framework},
  booktitle    = {The Twelfth International Conference on Learning Representations,
                  {ICLR} 2024, Vienna, Austria, May 7-11, 2024},
  publisher    = {OpenReview.net},
  year         = {2024},
  url          = {https://openreview.net/forum?id=VtmBAGCN7o},
  bibsource    = {dblp computer science bibliography, https://dblp.org}
}

@article{fun_search,
  author       = {Bernardino Romera{-}Paredes and
                  Mohammadamin Barekatain and
                  Alexander Novikov and
                  Matej Balog and
                  M. Pawan Kumar and
                  Emilien Dupont and
                  Francisco J. R. Ruiz and
                  Jordan S. Ellenberg and
                  Pengming Wang and
                  Omar Fawzi and
                  Pushmeet Kohli and
                  Alhussein Fawzi},
  title        = {Mathematical discoveries from program search with large language models},
  journal      = {Nature},
  volume       = {625},
  number       = {7995},
  pages        = {468--475},
  year         = {2024},
  url          = {https://doi.org/10.1038/s41586-023-06924-6},
  doi          = {10.1038/S41586-023-06924-6},
  bibsource    = {dblp computer science bibliography, https://dblp.org}
}

@article{ai_scientist,
  author       = {Chris Lu and
                  Cong Lu and
                  Robert Tjarko Lange and
                  Jakob N. Foerster and
                  Jeff Clune and
                  David Ha},
  title        = {The {AI Scientist}: Towards Fully Automated Open-Ended Scientific
                  Discovery},
  journal      = {CoRR},
  volume       = {abs/2408.06292},
  year         = {2024},
  url          = {https://doi.org/10.48550/arXiv.2408.06292},
  doi          = {10.48550/ARXIV.2408.06292},
  eprinttype   = {arXiv},
  eprint       = {2408.06292},
  bibsource    = {dblp computer science bibliography, https://dblp.org}
}

@misc{software_factory_formalization,
  author       = {Willison, Simon},
  title        = {How {StrongDM}'s {AI} team build serious software without even looking at the code},
  howpublished = {\url{https://simonwillison.net/2026/Feb/7/software-factory/}},
  note         = {Simon Willison's Weblog},
  year         = {2026},
  month        = feb,
  day          = {7}
}

@inproceedings{sky_discover,
author = {Liu, Shu and Cemri, Mert and Agarwal, Shubham and Krentsel, Alexander and Naren, Ashwin and Mang, Qiuyang and Li, Zhifei and Gupta, Akshat and Maheswaran, Monishwaran and Cheng, Audrey and Pan, Melissa and Boneh, Ethan and Ramchandran, Kannan and Sen, Koushik and Zaharia, Matei and Dimakis, Alexandros G. and Stoica, Ion},
title = {{SkyDiscover}: A Flexible, Adaptive Framework for {AI}-Driven Scientific and Algorithmic Discovery},
year = {2026},
isbn = {9798400724152},
publisher = {Association for Computing Machinery},
address = {New York, NY, USA},
url = {https://doi.org/10.1145/3786335.3813221},
doi = {10.1145/3786335.3813221},
booktitle = {Proceedings of the ACM Conference on AI and Agentic Systems},
pages = {1223--1227},
numpages = {5},
location = {San Jose, CA, USA},
series = {CAIS '26}
}

@article{auto_dev,
  author       = {Michele Tufano and
                  Anisha Agarwal and
                  Jinu Jang and
                  Roshanak Zilouchian Moghaddam and
                  Neel Sundaresan},
  title        = {{AutoDev}: Automated {AI}-Driven Development},
  journal      = {CoRR},
  volume       = {abs/2403.08299},
  year         = {2024},
  url          = {https://doi.org/10.48550/arXiv.2403.08299},
  doi          = {10.48550/ARXIV.2403.08299},
  eprinttype   = {arXiv},
  eprint       = {2403.08299},
  bibsource    = {dblp computer science bibliography, https://dblp.org}
}

@article{alpha_evolve,
  author       = {Alexander Novikov and
                  Ng{\^{a}}n Vu and
                  Marvin Eisenberger and
                  Emilien Dupont and
                  Po{-}Sen Huang and
                  Adam Zsolt Wagner and
                  Sergey Shirobokov and
                  Borislav Kozlovskii and
                  Francisco J. R. Ruiz and
                  Abbas Mehrabian and
                  M. Pawan Kumar and
                  Abigail See and
                  Swarat Chaudhuri and
                  George Holland and
                  Alex Davies and
                  Sebastian Nowozin and
                  Pushmeet Kohli and
                  Matej Balog},
  title        = {{AlphaEvolve}: {A} coding agent for scientific and algorithmic discovery},
  journal      = {CoRR},
  volume       = {abs/2506.13131},
  year         = {2025},
  url          = {https://doi.org/10.48550/arXiv.2506.13131},
  doi          = {10.48550/ARXIV.2506.13131},
  eprinttype   = {arXiv},
  eprint       = {2506.13131},
  bibsource    = {dblp computer science bibliography, https://dblp.org}
}

@inproceedings{kernel_bench,
  author       = {Anne Ouyang and
                  Simon Guo and
                  Simran Arora and
                  Alex L. Zhang and
                  William Hu and
                  Christopher R{\'{e}} and
                  Azalia Mirhoseini},
  editor       = {Aarti Singh and
                  Maryam Fazel and
                  Daniel Hsu and
                  Simon Lacoste{-}Julien and
                  Felix Berkenkamp and
                  Tegan Maharaj and
                  Kiri Wagstaff and
                  Jerry Zhu},
  title        = {{KernelBench}: Can {LLMs} Write Efficient {GPU} Kernels?},
  booktitle    = {Forty-second International Conference on Machine Learning, {ICML}
                  2025, Vancouver, BC, Canada, July 13-19, 2025},
  series       = {Proceedings of Machine Learning Research},
  volume       = {267},
  publisher    = {{PMLR} / OpenReview.net},
  year         = {2025},
  url          = {https://proceedings.mlr.press/v267/ouyang25a.html},
  bibsource    = {dblp computer science bibliography, https://dblp.org}
}

@article{bespoke_olap,
  author       = {Johannes Wehrstein and
                  Timo Eckmann and
                  Matthias Jasny and
                  Carsten Binnig},
  title        = {Bespoke {OLAP:} Synthesizing Workload-Specific One-size-fits-one Database
                  Engines},
  journal      = {Proc. {VLDB} Endow.},
  volume       = {19},
  number       = {11},
  pages        = {3759--3771},
  year         = {2026},
  url          = {https://www.vldb.org/pvldb/vol19/p3759-wehrstein.pdf},
  bibsource    = {dblp computer science bibliography, https://dblp.org}
}

@article{ai_software_factory,
  author       = {Anna Pavlenko and
                  Bogdan Crivat and
                  Brandon Haynes and
                  Carlo Curino and
                  Fotis Psallidas and
                  Jaro Slawinski and
                  Johannes Freischuetz and
                  Laura Pereira Sanchez and
                  Markus Weimer and
                  Mathieu B. Demarne and
                  Matthias Jasny and
                  Mauktik Gandhi and
                  Max Bovykin and
                  Mirco Milletari and
                  Purbasha Ghosh and
                  Qiushi Bai and
                  Raghu Ramakrishnan and
                  Rahul Pandita and
                  Sergiy Matusevich and
                  Shivaram Venkataraman and
                  Subru Krishnan and
                  Md. Tareq Mahmood and
                  Tiemo Bang and
                  K. Venkatesh Emani and
                  Xuan Zhao and
                  Yiwen Zhu},
  title        = {Towards an {AI} Software Factory for Data Systems},
  journal      = {CoRR},
  volume       = {abs/2609.36323},
  year         = {2026},
  url          = {https://doi.org/10.48550/arXiv.2609.36323},
  doi          = {10.48550/ARXIV.2609.36323},
  eprinttype   = {arXiv},
  eprint       = {2609.36323},
  bibsource    = {dblp computer science bibliography, https://dblp.org}
}

@inproceedings{shinka_evolve,
  author       = {Robert T. Lange and
                  Yuki Imajuku and
                  Edoardo Cetin},
  editor       = {Carl Vondrick and
                  Bharath Hariharan and
                  Colin Raffel and
                  Lerrel Pinto and
                  Diyi Yang and
                  Aleksandra Faust},
  title        = {{ShinkaEvolve}: Towards Open-Ended and Sample-Efficient Program Evolution},
  booktitle    = {The Fourteenth International Conference on Learning Representations,
                  {ICLR} 2026, Rio de Janeiro, Brazil, April 23-27, 2026},
  publisher    = {proceedings.iclr.cc},
  year         = {2026},
  url          = {https://proceedings.iclr.cc/paper\_files/paper/2026/hash/7886b9bafe76c52fd568db10ff9772df-Abstract-Conference.html},
  bibsource    = {dblp computer science bibliography, https://dblp.org}
}

@article{barbarians_at_the_gate,
  author       = {Audrey Cheng and
                  Shu Liu and
                  Melissa Z. Pan and
                  Zhifei Li and
                  Bowen Wang and
                  Alexander Krentsel and
                  Tian Xia and
                  Mert Cemri and
                  Jongseok Park and
                  Shuo Yang and
                  Jeff Chen and
                  Lakshya A. Agrawal and
                  Aditya Desai and
                  Jiarong Xing and
                  Koushik Sen and
                  Matei Zaharia and
                  Ion Stoica},
  title        = {Barbarians at the Gate: How {AI} is Upending Systems Research},
  journal      = {CoRR},
  volume       = {abs/2510.06189},
  year         = {2025},
  url          = {https://doi.org/10.48550/arXiv.2510.06189},
  doi          = {10.48550/ARXIV.2510.06189},
  eprinttype   = {arXiv},
  eprint       = {2510.06189},
  bibsource    = {dblp computer science bibliography, https://dblp.org}
}

@article{gen_db,
  author       = {Jiale Lao and
                  Immanuel Trummer},
  title        = {{GenDB}: The Next Generation of Query Processing - Synthesized, Not
                  Engineered},
  journal      = {CoRR},
  volume       = {abs/2603.02081},
  year         = {2026},
  url          = {https://doi.org/10.48550/arXiv.2603.02081},
  doi          = {10.48550/ARXIV.2603.02081},
  eprinttype   = {arXiv},
  eprint       = {2603.02081},
  bibsource    = {dblp computer science bibliography, https://dblp.org}
}

@article{jetstream,
  author       = {Akhilesh Balasingam and
                  Amadou Ngom and
                  Geoffrey X. Yu and
                  Tim Kraska},
  title        = {{JetStream}: Generating Query Accelerators for Existing Database Systems},
  journal      = {CoRR},
  volume       = {abs/2608.22476},
  year         = {2026},
  url          = {https://doi.org/10.48550/arXiv.2608.22476},
  doi          = {10.48550/ARXIV.2608.22476},
  eprinttype   = {arXiv},
  eprint       = {2608.22476},
  bibsource    = {dblp computer science bibliography, https://dblp.org}
}

@inproceedings{pie_code_optimization,
  author       = {Alexander Shypula and
                  Aman Madaan and
                  Yimeng Zeng and
                  Uri Alon and
                  Jacob R. Gardner and
                  Yiming Yang and
                  Milad Hashemi and
                  Graham Neubig and
                  Parthasarathy Ranganathan and
                  Osbert Bastani and
                  Amir Yazdanbakhsh},
  title        = {Learning Performance-Improving Code Edits},
  booktitle    = {The Twelfth International Conference on Learning Representations,
                  {ICLR} 2024, Vienna, Austria, May 7-11, 2024},
  publisher    = {OpenReview.net},
  year         = {2024},
  url          = {https://openreview.net/forum?id=ix7rLVHXyY},
  bibsource    = {dblp computer science bibliography, https://dblp.org}
}

@misc{metr_reward_hacking,
  title        = {Recent Frontier Models Are Reward Hacking},
  author       = {Von Arx, Sydney and Chan, Lawrence and Barnes, Beth},
  howpublished = {\url{https://metr.org/blog/2025-06-05-recent-reward-hacking/}},
  note         = {METR blog post},
  year         = {2025},
  month        = jun
}

@inproceedings{impossiblebench,
  author       = {Ziqian Zhong and
                  Aditi Raghunathan and
                  Nicholas Carlini},
  editor       = {Carl Vondrick and
                  Bharath Hariharan and
                  Colin Raffel and
                  Lerrel Pinto and
                  Diyi Yang and
                  Aleksandra Faust},
  title        = {{ImpossibleBench}: Measuring {LLMs}' Propensity of Exploiting Test Cases},
  booktitle    = {The Fourteenth International Conference on Learning Representations,
                  {ICLR} 2026, Rio de Janeiro, Brazil, April 23-27, 2026},
  publisher    = {proceedings.iclr.cc},
  year         = {2026},
  url          = {https://proceedings.iclr.cc/paper\_files/paper/2026/hash/ca688eb14e29701a11bdba6633186328-Abstract-Conference.html},
  bibsource    = {dblp computer science bibliography, https://dblp.org}
}

@article{kernelbench_verified,
  author       = {Yunxiang Zhang and
                  Ping Yu and
                  Jianyu Wang and
                  Max Fan and
                  Julian Reed and
                  Azalia Mirhoseini and
                  Will Su},
  title        = {{KernelBench-Verified}: Do {LLM}-Generated Kernels Actually Beat {PyTorch}?},
  journal      = {CoRR},
  volume       = {abs/2607.16241},
  year         = {2026},
  url          = {https://doi.org/10.48550/arXiv.2607.16241},
  doi          = {10.48550/ARXIV.2607.16241},
  eprinttype   = {arXiv},
  eprint       = {2607.16241},
  bibsource    = {dblp computer science bibliography, https://dblp.org}
}

@article{LAAFD,
  author       = {Maxim Moraru and
                  Kamalavasan Kamalakkannan and
                  Jered Dominguez{-}Trujillo and
                  Patrick Diehl and
                  Atanu Barai and
                  Julien Loiseau and
                  Zachary Kent Baker and
                  Howard Pritchard and
                  Galen M. Shipman},
  title        = {{LAAFD:} {LLM}-based Agents for Accelerated {FPGA} Design},
  journal      = {CoRR},
  volume       = {abs/2602.06085},
  year         = {2026},
  url          = {https://doi.org/10.48550/arXiv.2602.06085},
  doi          = {10.48550/ARXIV.2602.06085},
  eprinttype   = {arXiv},
  eprint       = {2602.06085},
  bibsource    = {dblp computer science bibliography, https://dblp.org}
}

@article{clarify_gpt,
author = {Mu, Fangwen and Shi, Lin and Wang, Song and Yu, Zhuohao and Zhang, Binquan and Wang, ChenXue and Liu, Shichao and Wang, Qing},
title = {{ClarifyGPT}: A Framework for Enhancing {LLM}-Based Code Generation via Requirements Clarification},
year = {2024},
issue_date = {July 2024},
publisher = {Association for Computing Machinery},
address = {New York, NY, USA},
volume = {1},
number = {FSE},
url = {https://doi.org/10.1145/3660810},
doi = {10.1145/3660810},
journal = {Proc. ACM Softw. Eng.},
month = jul,
articleno = {103},
numpages = {23}
}

@inproceedings{metr_time_horizons,
  author       = {Thomas Kwa and
                  Ben West and
                  Joel Becker and
                  Amy Deng and
                  Katharyn Garcia and
                  Max Hasin and
                  Sami Jawhar and
                  Megan Kinniment and
                  Nate Rush and
                  Sydney von Arx and
                  Ryan Bloom and
                  Thomas Broadley and
                  Haoxing Du and
                  Brian Goodrich and
                  Nikola Jurkovic and
                  Luke Harold Miles and
                  Seraphina Nix and
                  Tao Lin and
                  Neev Parikh and
                  David Rein and
                  Lucas Jun Koba Sato and
                  Hjalmar Wijk and
                  Daniel M. Ziegler and
                  Elizabeth Barnes and
                  Lawrence Chan},
  editor       = {Danielle Belgrave and
                  Cheng Zhang and
                  Laura N. Montoya and
                  Hsuan{-}Tien Lin and
                  Razvan Pascanu and
                  Piotr Koniusz and
                  Marzyeh Ghassemi and
                  Nancy Chen and
                  Iv{\'{a}}n Vladimir Meza Ru{\'{\i}}z and
                  Arturo Loaiza{-}Bonilla},
  title        = {Measuring {AI} Ability to Complete Long Software Tasks},
  booktitle    = {Advances in Neural Information Processing Systems 38: Annual Conference
                  on Neural Information Processing Systems 2025, NeurIPS 2025, San Diego,
                  CA, USA, December 2-7, 2025 / Mexico City, Mexico, November 30 - December
                  5, 2025},
  year         = {2025},
  url          = {http://papers.nips.cc/paper\_files/paper/2025/hash/85069585133c4c168c865e65d72e9775-Abstract-Conference.html},
  bibsource    = {dblp computer science bibliography, https://dblp.org}
}

@inproceedings{verilog_eval,
  author       = {Mingjie Liu and
                  Nathaniel Ross Pinckney and
                  Brucek Khailany and
                  Haoxing Ren},
  title        = {Invited Paper: {VerilogEval}: Evaluating Large Language Models for {Verilog}
                  Code Generation},
  booktitle    = {{IEEE/ACM} International Conference on Computer Aided Design, {ICCAD}
                  2023, San Francisco, CA, USA, October 28 - Nov. 2, 2023},
  pages        = {1--8},
  publisher    = {{IEEE}},
  year         = {2023},
  url          = {https://doi.org/10.1109/ICCAD57390.2023.10323812},
  doi          = {10.1109/ICCAD57390.2023.10323812},
  bibsource    = {dblp computer science bibliography, https://dblp.org}
}

@article{verilog_eval_revisited,
  author       = {Nathaniel Ross Pinckney and
                  Christopher Batten and
                  Mingjie Liu and
                  Haoxing Ren and
                  Brucek Khailany},
  title        = {Revisiting {VerilogEval}: {A} Year of Improvements in Large-Language
                  Models for Hardware Code Generation},
  journal      = {{ACM} Trans. Design Autom. Electr. Syst.},
  volume       = {30},
  number       = {6},
  pages        = {91:1--91:20},
  year         = {2025},
  url          = {https://doi.org/10.1145/3718088},
  doi          = {10.1145/3718088},
  bibsource    = {dblp computer science bibliography, https://dblp.org}
}

@inproceedings{RTLLM,
  author       = {Yao Lu and
                  Shang Liu and
                  Qijun Zhang and
                  Zhiyao Xie},
  title        = {{RTLLM:} An Open-Source Benchmark for Design {RTL} Generation with
                  Large Language Model},
  booktitle    = {Proceedings of the 29th Asia and South Pacific Design Automation Conference,
                  {ASPDAC} 2024, Incheon, Korea, January 22-25, 2024},
  pages        = {722--727},
  publisher    = {{IEEE}},
  year         = {2024},
  url          = {https://doi.org/10.1109/ASP-DAC58780.2024.10473904},
  doi          = {10.1109/ASP-DAC58780.2024.10473904},
  bibsource    = {dblp computer science bibliography, https://dblp.org}
}

@inproceedings{open_RTLLM,
  author       = {Shang Liu and
                  Yao Lu and
                  Wenji Fang and
                  Mengming Li and
                  Zhiyao Xie},
  editor       = {Jinjun Xiong and
                  Robert Wille},
  title        = {{OpenLLM-RTL}: Open Dataset and Benchmark for {LLM}-Aided Design {RTL}
                  Generation},
  booktitle    = {Proceedings of the 43rd {IEEE/ACM} International Conference on Computer-Aided
                  Design, {ICCAD} 2024, Newark Liberty International Airport Marriott,
                  NJ, USA, October 27-31, 2024},
  pages        = {60:1--60:9},
  publisher    = {{ACM}},
  year         = {2024},
  url          = {https://doi.org/10.1145/3676536.3697118},
  doi          = {10.1145/3676536.3697118},
  bibsource    = {dblp computer science bibliography, https://dblp.org}
}

@article{HLS-EVAL,
  author       = {Stefan Abi{-}Karam and
                  Callie Hao},
  title        = {Benchmarking Agentic {HLS} Design Tasks With {HLS-Eval}},
  journal      = {CoRR},
  volume       = {abs/2609.09526},
  year         = {2026},
  url          = {https://doi.org/10.48550/arXiv.2609.09526},
  doi          = {10.48550/ARXIV.2609.09526},
  eprinttype   = {arXiv},
  eprint       = {2609.09526},
  bibsource    = {dblp computer science bibliography, https://dblp.org}
}

@article{res_bench,
  author       = {Ce Guo and
                  Tong Zhao},
  title        = {{ResBench}: Benchmarking {LLM}-Generated {FPGA} Designs with Resource
                  Awareness},
  journal      = {CoRR},
  volume       = {abs/2503.08823},
  year         = {2025},
  url          = {https://doi.org/10.48550/arXiv.2503.08823},
  doi          = {10.48550/ARXIV.2503.08823},
  eprinttype   = {arXiv},
  eprint       = {2503.08823},
  bibsource    = {dblp computer science bibliography, https://dblp.org}
}

@article{agentic_frontier,
  author       = {Patrick Yubeaton and
                  Siddharth Garg and
                  Chinmay Hegde},
  title        = {Exploring the Agentic Frontier of {Verilog} Code Generation},
  journal      = {CoRR},
  volume       = {abs/2603.19347},
  year         = {2026},
  url          = {https://doi.org/10.48550/arXiv.2603.19347},
  doi          = {10.48550/ARXIV.2603.19347},
  eprinttype   = {arXiv},
  eprint       = {2603.19347},
  bibsource    = {dblp computer science bibliography, https://dblp.org}
}

@article{FPGAgent,
  author       = {Tianyu Wang and
                  Wenjie Wang and
                  Jianguo Yao and
                  Haibing Guan and
                  Xijun Li},
  title        = {{FPGAgent}: An {LLM}-Assisted Framework for Autonomous {HLS} Code Generation
                  and Verification in {FPGA} Environments},
  journal      = {CoRR},
  volume       = {abs/2608.23630},
  year         = {2026},
  url          = {https://doi.org/10.48550/arXiv.2608.23630},
  doi          = {10.48550/ARXIV.2608.23630},
  eprinttype   = {arXiv},
  eprint       = {2608.23630},
  bibsource    = {dblp computer science bibliography, https://dblp.org}
}

@misc{litellm,
  author       = {{BerriAI}},
  title        = {{LiteLLM}},
  year         = {2026},
  howpublished = {\url{https://github.com/BerriAI/litellm}},
  note         = {GitHub repository}
}
